\pdfoutput=1
\documentclass{article}
\usepackage{iclr2027_conference,times}

\usepackage{amsmath,amssymb}
\usepackage{booktabs}
\usepackage{graphicx}
\usepackage{wrapfig}
\usepackage{placeins}
\usepackage{microtype}
\usepackage{multirow}
\usepackage{tabularx}
\usepackage{xcolor}
\usepackage{fvextra}
\usepackage{tcolorbox}
\tcbuselibrary{breakable,skins}
\PassOptionsToPackage{hyphens}{url}
\usepackage{hyperref}
\hypersetup{
  hidelinks,
  pdftitle={WebDevHorizon: Evaluating Coding Agents on Complete Web Feature Delivery},
  pdfauthor={Lishui Fan, Zhiyuan Zhai, Jingyao Li, Michelle Shu, Bingjin Chen, Zheng-Fan Wu, Zhongxin Liu}
}
\usepackage{url}

\newcommand{\benchmark}{\textsc{WebDevHorizon}}

\title{\textsc{WebDevHorizon}: Evaluating Coding Agents on Complete Web Feature Delivery}

\author{\hspace{-6pt}\bfseries\small Lishui Fan$^{1,2,5}$, Zhiyuan Zhai$^{3,5}$, Jingyao Li$^{5}$, Michelle Shu$^{4,5}$, \\[1pt]
\hspace{-6pt}\bfseries\small Bingjin Chen$^{5}$, Zheng-Fan Wu$^{5\dagger}$, Zhongxin Liu$^{1,2\dagger}$ \\[4pt]
\hspace{-6pt}\normalfont\small $^{1}$College of Computer Science and Technology, Zhejiang University, China \\[1pt]
\hspace{-6pt}\normalfont\small $^{2}$The State Key Laboratory of Blockchain and Data Security, Zhejiang University, China \\[1pt]
\hspace{-6pt}\normalfont\small $^{3}$Fudan University, China \quad $^{4}$Cornell University, USA \quad $^{5}$Baidu Inc., China
}

\iclrfinalcopy
\begin{document}

\maketitle
\begingroup
\renewcommand\thefootnote{\fnsymbol{footnote}}
\footnotetext[2]{Corresponding authors.}
\endgroup

\begin{abstract}
Driven by rapid advances in large language models, autonomous coding agents are increasingly applied to full-stack Web development. Existing benchmarks, however, typically evaluate either the resolution of isolated repository-level issues or the greenfield development of Web applications from scratch. In practice, developers regularly implement user-facing features within established Web codebases. Delivering such features is inherently a long-horizon, cross-layer endeavor: an agent must understand and modify frontend interfaces, backend logic, and often database schemas, while keeping states synchronized across these layers through iterative test and runtime feedback. Yet, it remains uncertain how reliably autonomous agents can complete such full-stack feature implementation tasks.
In this paper, we introduce WebDevHorizon, a benchmark for long-horizon, full-stack Web feature delivery.
It comprises 114 tasks obtained from 52 releases across 24 public repositories. Each task corresponds to a product feature shipped by the repository maintainers, with its behavioral requirements reconstructed from the project's development history. To evaluate feature-level behavioral completeness, WebDevHorizon maps these requirements to executable checks of component behavior, API contracts, persistent state, and browser workflows as needed. The environments and test suites are human-verified, and a task is resolved only when all target and regression checks pass. Evaluating nine frontier LLMs with \texttt{mini-swe-agent} highlights the difficulty of long-horizon delivery: across trajectories averaging 61--195 agent steps per task, models resolve 13.16\%--54.39\% of tasks, led jointly by Opus 5.5 and GPT-6.1-Sol.
\end{abstract}

\section{Introduction}
\label{sec:introduction}

Driven by rapid advances in large language models for software engineering~\citep{fan2025codechange}, autonomous coding agents are increasingly applied to full-stack Web development~\citep{anthropic2025coding}.
In real-world development, a central demand is delivering complete, user-facing features within established Web codebases, where over half of surveyed engineers report full-stack responsibilities~\citep{huang2025professional}.

Full-stack feature delivery in web applications introduces distinct challenges for coding agents. First, delivery is a long-horizon task requiring coordinated changes across the frontend, backend, and, where necessary, persistent application state or services. These dependencies may also cross programming-language boundaries. Second, verifying delivery requires checking the requested behavior and potential regressions across the affected layers, using component tests, HTTP/API checks, database assertions, and browser workflows as appropriate.
Yet existing benchmarks do not systematically target complete, cross-layer feature delivery in established codebases. Repository-level benchmarks cover bug fixing and feature implementation, but are not designed specifically to evaluate coordinated frontend and backend feature development across diverse existing Web applications~\citep{jimenez2024swebench,yang2025swebenchm,miserendino2025swelancer,zhou2026featurebench,jiang2026doc2feat,chen2026featbench}. Meanwhile, benchmarks that do target full-stack web applications focus on greenfield generation from scratch~\citep{lu2026fullstack,tran2026vibecode}, omitting the challenge of navigating, extending, and preserving established production systems (see Table~\ref{tab:benchmark_comparison}).

\begin{table*}[!htbp]
\centering
\caption{Comparison of task units and execution evidence across coding benchmarks.}
\label{tab:benchmark_comparison}
\footnotesize
\setlength{\tabcolsep}{3pt}
\renewcommand{\arraystretch}{1.0}
\begin{tabularx}{\textwidth}{@{}>{\raggedright\arraybackslash}p{0.31\textwidth} >{\raggedright\arraybackslash}X c c c c@{}}
\toprule
\multirow{2}{*}{\textbf{Benchmark}} & \multirow{2}{*}{\textbf{Task unit}} & \multirow{2}{*}{\textbf{Lang.}} & \multicolumn{3}{c}{\textbf{Evaluation evidence}} \\
\cmidrule(lr){4-6}
& & & \shortstack{\textbf{Code}\\\textbf{tests}} & \shortstack{\textbf{Live API}\\\textbf{/ state}} & \shortstack{\textbf{Browser}\\\textbf{checks}} \\
\midrule
SWE-bench~\citep{jimenez2024swebench} & Repository issue & Py & $\bullet$ & -- & -- \\
SWE-bench Multimodal~\citep{yang2025swebenchm} & Visual repository issue & JS/TS & $\bullet$ & -- & $\circ$ \\
SWE-Lancer (IC)~\citep{miserendino2025swelancer} & Freelance engineering job & JS/TS & -- & -- & $\bullet$ \\
FeatureBench~\citep{zhou2026featurebench} & Test-isolated feature & Py & $\bullet$ & -- & -- \\
Doc2Feat-Bench~\citep{jiang2026doc2feat} & Documented feature & Py & $\bullet$ & -- & -- \\
FeatBench~\citep{chen2026featbench} & Release-linked feature & Py & $\bullet$ & -- & -- \\
ABC-Bench~\citep{yang2026abc} & Backend task & Multi. & -- & $\bullet$ & -- \\
\midrule
FullStack-Bench~\citep{lu2026fullstack} & New Web application & JS/TS, Py & -- & $\bullet$ & $\bullet$ \\
Vibe Code Bench~\citep{tran2026vibecode} & New Web application & JS/TS & -- & $\circ$ & $\bullet$ \\
WebGen-Bench~\citep{lu2025webgenbench} & New website & JS/TS & -- & -- & $\bullet$ \\
\midrule
\textbf{\benchmark{} (ours)} & \textbf{Shipped full-stack feature} & \textbf{Multi.} & $\bullet$ & $\bullet$ & $\bullet$ \\
\bottomrule
\end{tabularx}
\par\smallskip
\begin{minipage}{\textwidth}
\footnotesize
Benchmark-level evidence: $\bullet$ explicit; $\circ$ limited/indirect; -- not separately specified.
\textit{Multi.}: multiple languages.
\end{minipage}
\end{table*}

To address these evaluation gaps, an evaluation framework for full-stack web feature delivery should satisfy three design principles:
\begingroup
\settowidth{\leftmargini}{1.}
\addtolength{\leftmargini}{\labelsep}
\begin{enumerate}
    \setlength{\itemsep}{0pt}
    \item \textbf{Shipped product feature as task unit.} Each task should represent one complete feature in an existing Web application, with coordinated frontend and backend changes and, where needed, database changes. Where required by the feature, these changes may span multiple programming languages, requiring the agent to coordinate behavior and interfaces across language boundaries.
    \item \textbf{Natural product request as task interface.} The agent should receive a natural-language request stating the desired capability from a user or stakeholder perspective. The request may specify required public interface names and behavior; the agent must locate the affected code and state and decide how to implement the change.
    \item \textbf{Feature-dependent, multi-surface evidence.}  Evaluation must verify the feature's target behavior and guard against regressions across relevant observable surfaces, including component logic, API contracts, persistent database state, and browser-visible workflows.
\end{enumerate}
\endgroup

To operationalize these principles, we introduce \benchmark{}, comprising 114 full-stack feature tasks reconstructed from 52 releases across 24 public Web repositories. The selected codebases span diverse frontend frameworks (e.g., React, Vue), backend runtimes (e.g., Node.js, Python), and database engines (e.g., PostgreSQL, SQLite). Each task centers on a user-facing capability originally shipped by maintainers in a production release.

We construct \benchmark{} in the following stages: First, rather than treating individual pull requests (PRs) as isolated tasks, we reconstruct feature boundaries from release notes and linked merged PRs. Release notes supply product-level descriptions of maintainer-shipped changes~\citep{yu2009mining,bi2020empirical}, while linked merged PR records provide implementation evidence. We decompose this evidence into behavioral requirements, grouping related PRs into one task when they support the same product capability. Second, a human expert and a language model collaboratively draft each task prompt from a stakeholder perspective, specifying intended behavior and constraints without leaking internal file paths, implementation hints, or prescriptive test checklists. Third, we assess repository-native tests against the behavioral requirements and supplement incomplete coverage with targeted checks across component logic, HTTP/API contracts, persistent database state, and real-browser workflows as needed. Finally, three experts review each candidate task to ensure that it reflects the shipped feature, clearly specifies the expected behavior and constraints, and includes executable checks covering the stated requirements. We revise each task until all three agree that the identified issues have been addressed. Admission to \benchmark{} further requires differential execution: all target checks must fail on the initial repository state for the intended reasons and pass on the reference implementation, while all regression checks must pass in both states. A task is considered resolved only when the agent's implementation passes every declared target and regression check.

Evaluating nine frontier LLMs (Opus 5.5~\citep{anthropic2026opus55}, GPT-6.1-Sol~\citep{openai2026gpt61sol}, GPT-5.6-Sol~\citep{openai2026gpt56sol}, Kimi-K3~\citep{moonshot2026kimik3}, DeepSeek-V4-Pro~\citep{deepseek2026v4}, DeepSeek-V4-Flash~\citep{deepseek2026v4flash}, GLM-5.2~\citep{zai2026glm52}, Hy3~\citep{tencent2026hy3}, and Qwen3.7-Max~\citep{qwen2026qwen37max}) using \texttt{mini-swe-agent}~\citep{minisweagent2025} at their highest supported reasoning effort yields resolution rates between 13.16\% and 54.39\%. Opus 5.5 and GPT-6.1-Sol each resolve 62 of 114 tasks (54.39\%); both leave nearly half of the tasks unresolved. Across all models, performance drops consistently on tasks requiring larger reference implementations or database schema migrations. We further find substantial limitations in models' use and generation of tests: across models, only 17.3\%--60.7\% of tasks with a passing last observed local test run are ultimately resolved. We release \benchmark{} and our evaluation scripts\footnote{\url{https://github.com/ZJUFLS/WebDevHorizon}} to support reproducibility and further research.

\section{Related Work}
\label{sec:related_work}
Repository-level software engineering benchmarks evaluate coding agents through executable tests in existing repositories. While early efforts focus on issue resolution and bug fixing~\citep{jimenez2024swebench,vergopoulos2025setupagent,yang2025swebenchm,miserendino2025swelancer,jiang2026agentic}, recent benchmarks increasingly target feature implementation. Much of this work centers on Python repositories: FEA-Bench validates feature-adding pull requests with unit tests~\citep{li2025feabench}; Doc2Feat-Bench pairs documentation changes with feature pull requests and repository tests~\citep{jiang2026doc2feat}; FeatBench synthesizes natural-language requirements from reference patches~\citep{chen2026featbench}; and FeatureBench derives callable interfaces by tracing test dependency graphs rather than using pull requests directly~\citep{zhou2026featurebench}. Across languages, ABC-Bench masks endpoint logic in existing backend repositories and evaluates deployed services via API tests~\citep{yang2026abc}. At a broader task granularity, SWE-EVO evaluates entire release deltas that can combine features, bug fixes, and maintenance~\citep{thai2025sweevo}. \benchmark{} differs in its task formulation: rather than evaluating isolated pull requests or release deltas, \benchmark{} focuses on complete full-stack feature delivery in existing Web applications, requiring coordinated frontend and backend changes and, where necessary, changes to persistent state or services.

Another line of research investigates end-to-end Web generation. Benchmarks such as FullStack-Bench and Vibe Code Bench evaluate synthesizing complete Web applications from scratch~\citep{lu2026fullstack,tran2026vibecode}, while WebArena examines autonomous agents operating existing websites~\citep{zhou2024webarena}. Because unconstrained greenfield generation produces arbitrary architectures, these benchmarks frequently rely on autonomous agents or LLM judges, which may introduce evaluation noise. Moreover, building applications from scratch bypasses the core realities of real-world software engineering: navigating established codebases, adhering to existing architectures, and safeguarding against regressions. In contrast, \benchmark{} anchors tasks in mature Web repositories with fixed interface contracts, evaluating feature delivery through deterministic, multi-surface executable tests without relying on LLM judges.

\section{\benchmark{}}
\label{sec:construction}
\begin{figure}[tp]
  \centering
  \includegraphics[width=\linewidth]{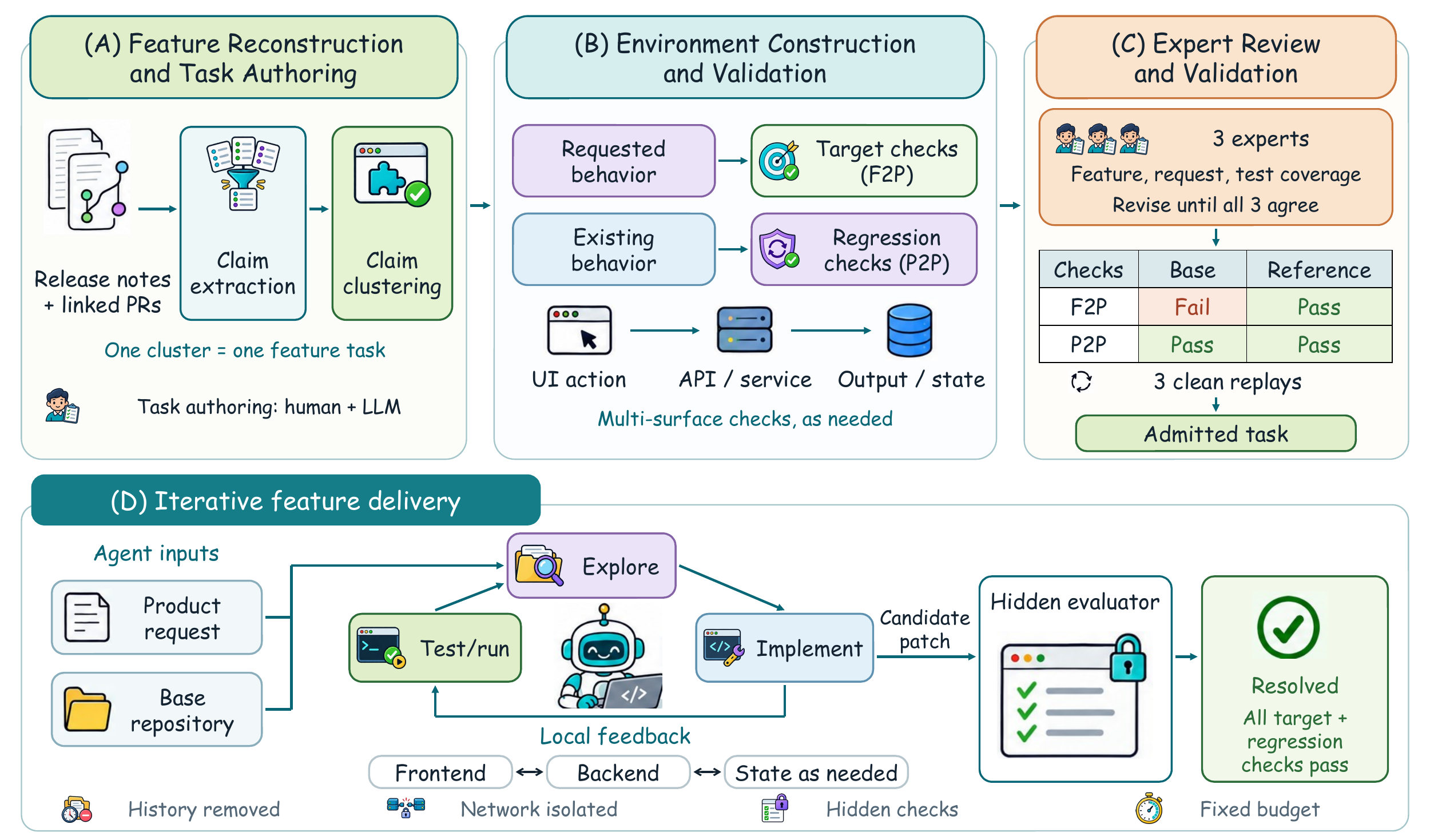}
  \caption{\benchmark{} construction and evaluation protocol.}
  \label{fig:construction}
\end{figure}

\benchmark{} comprises 114 tasks from 52 releases across 24 repositories. Figure~\ref{fig:construction} summarizes the benchmark construction pipeline and evaluation interface.

\subsection{Task Definition and Evaluation Contract}
\label{sec:task_definition}

Each task pairs an existing full-stack Web repository at a fixed base commit with a natural-language request for a complete product feature. Written from a stakeholder's perspective, the request specifies the desired capability and necessary public interface constraints without disclosing internal file paths or implementation guidance. The agent must inspect the codebase and produce a repository patch, while the reference implementation and task evaluator remain strictly hidden during execution.

Following the evaluation convention of repository benchmarks~\citep{jimenez2024swebench}, each task specifies fail-to-pass (F2P) target checks that verify the requested capability and pass-to-pass (P2P) regression checks that safeguard existing functionality. F2P checks fail on the base commit and pass on the reference implementation, whereas P2P checks pass across both states. An agent resolves a task if and only if all declared F2P and P2P checks pass on the modified repository within its containerized environment.

\subsection{Source Applications and Releases}
\label{sec:feature_discovery}

We collect tasks from actively maintained full-stack Web repositories on GitHub across five application domains: business and operations, collaboration and content management, personal applications, media services, and education. To ensure code quality and community relevance, we require each repository to have at least 500 stars, prioritizing those with higher adoption (Table~\ref{tab:repository_activity}).

To capture recent product-development needs and reduce potential contamination, we start from release notes published in 2026 and inspect their linked, merged PRs. Because release notes summarize customer-facing capabilities shipped by maintainers, they provide an authentic basis for defining product features~\citep{yu2009mining,bi2020empirical} (Figure~\ref{fig:construction}(A)). The source pool contains 223 release notes. Among their linked PRs, we exclude those limited to documentation updates, dependency updates, or maintenance unrelated to product functionality, and retain those that modify implementation code for subsequent feature reconstruction.

\subsection{Feature Reconstruction and Task Authoring}
\label{sec:behavior_specification}
\label{sec:request_authoring}

PR boundaries do not necessarily coincide with product requirements: a single PR can mix a user-facing feature with refactoring or other maintenance~\citep{dibiase2019effects}. We therefore reconstruct tasks around observable product behavior rather than treating each PR as a task.
For each release entry and linked PRs, we extract user-observable requirements from the release notes, PR descriptions, and code diffs using the claim-extraction prompt in Appendix~\ref{app:feature_prompts}. The prompt cross-references claimed behavior with the underlying code diffs, discarding entries that lack concrete implementation evidence. 
Each resulting claim specifies a distinct operational outcome, yielding 4,514 candidate claims.

We then cluster these claims into feature candidates using the feature-grouping prompt in Appendix~\ref{app:feature_prompts} (Figure~\ref{fig:construction}(A)). 
This isolates self-contained product capabilities, separating unrelated operations even when co-occurring in the same PR. The resulting boundary anchors both downstream artifacts: its constituent claims determine the functional requirements specified in the task request and define the observable behaviors verified by the target checks.

To select full-stack tasks, we retain candidates whose reference patches span both frontend and backend modules, and identify database migrations where present, based on the architectural path heuristics in Appendix~\ref{app:path_classification}.
We exclude candidates that share PRs with other features to ensure task independence. Inspired by prior work that applies patch-size limits during task collection~\citep{badertdinov2025swerebench,jain2025r2e}, we cap reference patches at 80 files and 3,000 modified lines to bound implementation scope. Finally, assisted by frontier LLMs\footnote{We use Opus-5 for candidate review, request drafting, and supplemental-check generation.}, we review each candidate, verifying that the feature forms a coherent capability with complete source evidence.

To mirror realistic development, we draft product requests from a user or stakeholder perspective with frontier LLM assistance. Each request specifies only the intended capability and required public interface contracts, without providing internal file paths, code locations, or prescriptive checklists. We audit each draft against its associated claims to verify behavioral accuracy and prevent information leakage (Appendix~\ref{app:candidate_review_prompt}), yielding 176 reviewed requests. Finally, we anchor each task to its base commit and assemble the maintainers' merged changes into a reference patch for subsequent validation.

\subsection{Environment Construction and Validation}
\label{sec:checks_environments}
\label{sec:admission_gates}

For each candidate, we build a containerized environment at its base commit through LLM-assisted configuration and manual inspection, resolving runtime or environment issues by repairing dependency manifests, build scripts, and service definitions. Where tasks require a live application, we connect frontend interfaces to backend services and initialize necessary databases and fixture data. We verify that all dependencies install cleanly, background services start reliably, and the test harness executes without infrastructure errors, discarding candidates with unresolved build, startup, or test-execution failures.

In each environment, we construct a task-specific evaluator from the feature's claims (Figure~\ref{fig:construction}(B)). Passing repository tests does not necessarily establish complete feature delivery~\citep{beller2017developer,wang2026swebench}; for instance, a study of GitHub Java projects reports a median branch coverage of approximately 43\% among the 310 projects with coverage measurements~\citep{khatami2024quality}.  We reuse applicable repository tests and use frontier LLMs to draft supplemental checks for claimed behaviors those tests do not exercise. Guided by the claims and existing test framework, the models generate checks at the relevant execution surfaces: component tests for frontend interactions, HTTP/API checks for service behavior, database assertions for persistent effects, and Playwright browser workflows for operations spanning layers, as needed. Across \benchmark{}, all 114 task packages include dedicated supplemental test files. Any missing execution dependencies identified during test development trigger further environment repairs.
Appendix~\ref{app:running_example} illustrates end-to-end feature delivery through a selective envelope duplication task from Documenso.

Three experts then review each candidate task against its source evidence, product request, and evaluator. They check that the claims match the shipped feature, the request clearly states the expected behavior and constraints, and the checks exercise the claimed outcomes across the relevant architectural layers. We revise each task until all three agree that the identified issues have been addressed (see Appendix~\ref{app:supplemental_checks} for details).

We validate each candidate through differential execution gating between the base commit and the reference implementation (Figure~\ref{fig:construction}(C)). This construction gate requires all F2P target checks to fail on the base commit specifically due to the missing capability and pass on the reference implementation, with all P2P regression checks passing across both states.
Following repeated-execution protocols from recent executable coding benchmarks~\citep{huang2026deepswe,wang2025swebenchpp,deng2026evoclaw}, we replay each task three times in clean, identically pinned environments. Candidates are admitted only if all checks yield deterministic outcomes across all replays; any flakiness or platform error triggers repair or exclusion. This yields 114 validated tasks, each pairing a product request and base commit with an isolated container and a hidden multi-surface evaluator.

\subsection{Dataset Characteristics}

\begin{figure*}[!htbp]
  \centering
  \begin{minipage}[t]{0.70\textwidth}
    \vspace{0pt}
    \centering
    \includegraphics[width=\linewidth]{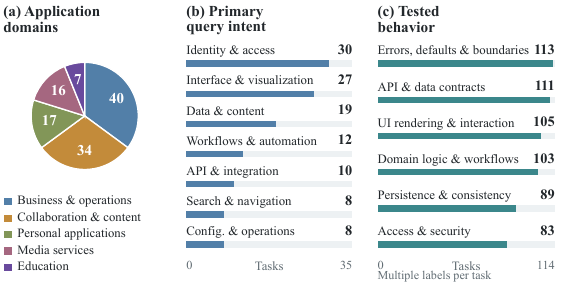}
  \end{minipage}\hfill
  \begin{minipage}[t]{0.285\textwidth}
    \vspace{0pt}
    \centering
    \makeatletter\def\@captype{table}\makeatother
    \setlength{\abovecaptionskip}{0pt}
    \setlength{\belowcaptionskip}{5pt}
    \caption{Median task attributes.}
    \label{tab:task_attributes}
    \scriptsize
    \setlength{\tabcolsep}{2pt}
    \renewcommand{\arraystretch}{1.08}
    \begin{tabular}{@{}llr@{}}
      \toprule
       & & Median \\
      \midrule
      Query & Length (words) & 448 \\
      \midrule
      \multirow{2}{*}{Codebase} & \# Lines (non-test) & 429K \\
       & \# Files (non-test) & 2,201.5 \\
      \midrule
      \multirow{3}{*}{Gold patch} & \# Lines edited & 336.5 \\
       & \# Files edited & 10.5 \\
       & \# Functions edited & 23 \\
      \midrule
      \multirow{2}{*}{Tests} & \# Fail to Pass & 9 \\
       & \# Pass to Pass & 3 \\
      \bottomrule
    \end{tabular}
  \end{minipage}\par
  \setlength{\abovecaptionskip}{4pt}
  \setlength{\belowcaptionskip}{0pt}
  \caption{All 114 tasks by \textbf{(a)} application domain, \textbf{(b)} primary query intent, and \textbf{(c)} tested behavior. Panels (a)--(b) assign one label per task; panel (c) allows multiple labels per task based on declared F2P target and P2P regression checks.}
  \label{fig:benchmark_characteristics}
  \label{fig:benchmark_composition_query}
  \label{fig:benchmark_composition}
  \label{fig:benchmark_test_categories}
\end{figure*}

\benchmark{} comprises 114 full-stack feature tasks from 52 releases published in 2026\footnote{January 4--July 29, 2026.} across 24 public Web repositories, spanning five domains: business and operations, collaboration and content management, personal applications, media services, and education.
Table~\ref{tab:task_attributes} summarizes task and evaluator sizes. All 114 reference implementations modify frontend and backend code; 11 (9.6\%) also modify database schemas or migrations (Appendix~\ref{app:path_classification}). Detailed distributions appear in Appendix~\ref{app:dataset_statistics}.

\paragraph{Application and requirement diversity.}
The benchmark spans diverse real-world software domains and feature intents (Figure~\ref{fig:benchmark_characteristics}(a--b)). The largest application domains are business and operations (40 tasks) and collaboration and content management (34 tasks). Across seven primary product intent categories, the most frequent are identity and access and interface and visualization.

\paragraph{Behavioral claims and test coverage.}
In total, the benchmark comprises 254 audited behavioral claims, with a median of 2 claims per task (ranging from 1 to 8). Each claim defines an observable invariant or workflow, which often consolidates multiple input variations or access conditions under a unified requirement.
To examine whether our evaluation extends beyond simple happy-path scenarios, we classify task checks into concrete behavioral categories. These categories cover UI behavior, error handling and boundary conditions, API contracts, and state mutations. Across the benchmark, 105 tasks verify UI rendering and interaction, 113 inspect error handling, defaults, and boundary conditions, and 111 evaluate API contracts and data serialization (Figure~\ref{fig:benchmark_characteristics}(c)). Individual tasks can belong to multiple categories, reflecting the range of behaviors checked within a single feature (see Appendix~\ref{app:dataset_statistics} for the annotation rubrics). At the execution level, these checks are grounded in the runtime layer where each behavior is observable: 34 tasks run 222 Playwright checks in a real browser, and 53 further tasks test frontend rendering and interaction through component checks. The remaining 27 tasks verify outcomes observable in application state, API responses, or server-rendered HTML through backend unit and API checks, with persistence checks in six of them. For these 27 tasks, the checks do not directly verify that the user interaction triggers the request or that the live UI updates correctly.

\section{Evaluation Design}
\label{sec:evaluation}

\paragraph{Models.}
We evaluate nine frontier LLMs, covering both proprietary and open-source models: Opus 5.5~\citep{anthropic2026opus55}, GPT-6.1-Sol~\citep{openai2026gpt61sol}, GPT-5.6-Sol~\citep{openai2026gpt56sol}, Kimi-K3~\citep{moonshot2026kimik3}, DeepSeek-V4-Pro~\citep{deepseek2026v4}, DeepSeek-V4-Flash (\texttt{DeepSeek-V4-Flash-0731})~\citep{deepseek2026v4flash}, GLM-5.2~\citep{zai2026glm52}, Hy3~\citep{tencent2026hy3}, and Qwen3.7-Max~\citep{qwen2026qwen37max}. We configure each model at its highest supported reasoning effort to evaluate it under a high-reasoning-budget setting.

\paragraph{Agent.}
We use mini-swe-agent as the fixed, model-agnostic scaffold for the headline comparison, giving every model the same \texttt{bash} interface and shared prompt so that scores primarily reflect model capability rather than harness design~\citep{minisweagent2025,huang2026deepswe}. To evaluate the influence of harness engineering, we additionally test GPT-6.1-Sol with Codex and Opus 5.5 with Claude Code on our stratified 40-task subset in their native environments, quantifying performance differences between vendor-specialized agent products and a standardized scaffold. Both native harnesses run in their full native setup at maximum reasoning effort (Appendix~\ref{app:native_harness}).

\paragraph{Evaluation Metrics.}
The primary metric is task-level resolved rate: the fraction of tasks for which every F2P target check and P2P regression check passes.
We additionally report mean agent steps, input and output tokens, and estimated inference cost.

\paragraph{Evaluation Sets and Isolation.}

All headline evaluations run across the identical set of 114 tasks (detailed execution protocols in Appendix~\ref{app:analysis_protocol}). To prevent information leakage, the agent receives strictly the natural-language request and a codebase snapshot at the base commit stripped of all Git commit history, ensuring reference patches, release notes, and historical commits cannot be retrieved. 

Each attempt launches a fresh Docker container from the pinned task image with a clean checkout of the base commit and reset database fixtures. The container operates with no outbound internet access; necessary application services communicate exclusively over an isolated Docker network. To accommodate complex feature delivery, we allocate an interaction budget of up to 7,200 seconds for the agent, providing sufficient time to explore the codebase, implement multi-file changes, and iterate against local tests~\citep{huang2026deepswe}. Afterward, an independent evaluator receives up to 1,800 seconds to execute the hidden F2P target and P2P regression checks.

\section{Results and Analysis}
\label{sec:results}

\subsection{Results}

Table~\ref{tab:main_results} reports the performance of nine coding models on \benchmark{} using the mini-swe-agent scaffold. Following prior work~\citep{swebenchpro,swebenchlive,yang2025swebenchm}, we report Pass@1 as the resolved rate. To balance evaluation cost, we evaluate all nine models on a controlled 20-task subset under Avg@3 (Appendix~\ref{app:avg3}) and observe results consistent with our primary findings.

We observe that current coding models still struggle to satisfy the complete feature specifications evaluated by the benchmark. Across the nine models, resolved rates range from 13.16\% to 54.39\%; Opus 5.5 and GPT-6.1-Sol achieve the highest resolved rate of 54.39\% at maximum reasoning effort, leaving nearly half of the tasks unresolved. Following SWE-Bench Pro V2~\citep{dan2026sweprov2}, we further isolate a diagnostic Hard subset of the 59 tasks resolved by at most three models, where resolution falls to 1.7--23.7\% and leaves substantial headroom for future evaluations (Appendix~\ref{app:hard_subset}). Supporting that these gaps reflect genuine capability bottlenecks rather than evaluation artifacts, a manual audit of 100 sampled unresolved runs finds zero false negatives from unstated identifiers or structural assumptions, and check-source ablations find no evidence that Opus-5-drafted supplemental checks confer an advantage to Opus 5.5 (Appendix~\ref{app:check_validity}).

\begin{table*}[!htbp]
  \centering
  \small
  \caption{Performance and resource use under mini-swe-agent on \benchmark{}.}
  \label{tab:main_results}
  \setlength{\tabcolsep}{4pt}
  \begin{tabular}{lccccc}
    \toprule
    \multirow{2}{*}{Model (Reasoning Effort)} & \multirow{2}{*}{Resolved (\%)} & \multirow{2}{*}{Avg. Agent Steps} & \multicolumn{2}{c}{Avg. Tokens (M)} & \multirow{2}{*}{Avg. Cost} \\
    \cmidrule(lr){4-5}
    & & & In & Out & \\
    \midrule
    Opus 5.5 (max) & \textbf{54.39} & 72.58 & 3.707 & 0.042 & \$6.18 \\
    GPT-6.1-Sol (max) & \textbf{54.39} & 61.37 & 7.871 & 0.046 & \$1.86 \\
    GPT-5.6-Sol (max) & 48.25 & 87.45 & 15.982 & 0.110 & \$18.62 \\
    Kimi-K3 (max) & 47.37 & 178.80 & 20.821 & 0.083 & \$8.04 \\
    DeepSeek-V4-Pro (max) & 46.49 & 184.00 & 32.679 & 0.089 & \$0.28 \\
    DeepSeek-V4-Flash (max) & 42.11 & 195.01 & 29.854 & 0.141 & \$0.18 \\
    GLM-5.2 (max) & 31.58 & 176.09 & 15.408 & 0.064 & CNY~33.62 \\
    Hy3 (high) & 21.05 & 125.18 & 8.771 & 0.070 & \$0.61 \\
    Qwen3.7-Max (xhigh) & 13.16 & 114.33 & 7.329 & 0.029 & CNY~21.42 \\
    \bottomrule
  \end{tabular}
\end{table*}

The models reveal clear trade-offs across resolution performance, interaction efficiency, and inference cost. While Opus 5.5 and GPT-6.1-Sol achieve identical top resolution (54.39\%), both also operate with the highest step efficiency, averaging 72.58 and 61.37 agent steps per task compared with 87.45 steps for GPT-5.6-Sol and 176.09--195.01 steps for GLM-5.2, Kimi-K3, DeepSeek-V4-Pro, and DeepSeek-V4-Flash. Benefiting from a 95.9\% prompt-cache hit rate and lower per-token pricing, GPT-6.1-Sol reduces mean per-task cost to \$1.86 compared with \$6.18 for Opus 5.5 at a 67.4\% cache hit rate and \$18.62 for GPT-5.6-Sol (Appendix~\ref{app:analysis_protocol}). DeepSeek-V4-Pro delivers competitive performance, resolving 46.49\% of tasks at an average cost of \$0.28 per instance. Among USD configurations, DeepSeek-V4-Flash has the lowest mean cost (\$0.18) but requires the most steps (195.01) while resolving 42.11\%.

\subsection{Analysis}

To understand what impedes feature delivery, we analyze how task complexity, agent validation behavior, and execution scaffolds shape performance, concluding with a qualitative investigation of failure mechanisms (extraction protocols in Appendix~\ref{app:analysis_protocol} and case evidence in Appendix~\ref{app:analysis_cases}).

\begin{figure}[tbp]
  \centering
  \includegraphics[width=\linewidth,trim=0 7bp 0 10bp,clip]{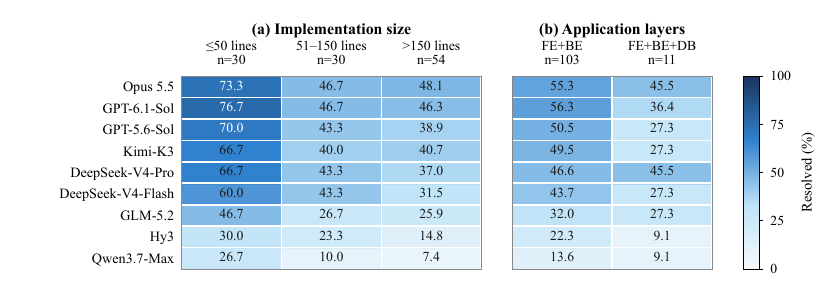}
  \caption{Resolved rates (\%) by reference implementation size and application layers (FE: frontend; BE: backend; DB: database).}
  \label{fig:task_size_rates}
\end{figure}

\paragraph{Task scale and database migrations sharply reduce resolution rates.}
Resolution rates across the nine models decline sharply with implementation size (Figure~\ref{fig:task_size_rates}), dropping from 26.7--76.7\% on small features ($\le$50 lines) to 7.4--48.1\% on changes exceeding 150 lines. Task scale also alters model rankings: while GPT-6.1-Sol leads on small features (76.7\%) and ties Opus 5.5 on medium-sized changes of 51--150 lines (46.7\%), Opus 5.5 exhibits greater resilience on larger tasks exceeding 150 lines (48.1\%). Tasks that require database schema or migration changes alongside frontend and backend modifications (11 tasks) prove challenging across the board, with every model resolving only one to five instances.

\begin{figure}[!htbp]
  \centering
  \includegraphics[width=\linewidth,trim=0 7bp 0 10bp,clip]{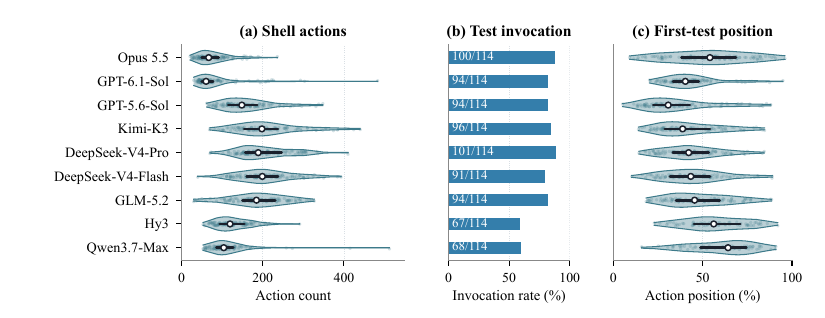}
  \caption{Agent interaction and validation. (a) Shell-action counts. (b) Histories with a recognized test invocation, labeled as count/114. (c) First-test action positions among histories in (b). White dots and dark segments mark medians and interquartile ranges; faint points show individual histories.}
  \label{fig:trajectory_behavior}
\end{figure}

\paragraph{Early cross-layer validation guides efficient full-stack delivery.}
Models that validate earlier and structure changes around explicit test contracts navigate long-horizon tasks more efficiently. Figure~\ref{fig:trajectory_behavior} shows the distributions of shell-action counts and first-test positions, and Table~\ref{tab:main_results} shows mean agent steps. Across models, recognizable test invocations occur in 58.8\%--88.6\% of trajectories, but the timing of validation diverges sharply: GPT-5.6-Sol and GPT-6.1-Sol initiate testing at medians of 30.7\% and 40.3\% into their action sequences, validating markedly earlier than Hy3 (56.2\%) and Qwen3.7-Max (64.2\%). Disciplined verification accompanies more compact execution: GPT-6.1-Sol and Opus 5.5 achieve the shortest median trajectories of 60.5 and 67.0 shell actions (44 and 64 agent steps), compared with 189.0--199.0 shell actions for DeepSeek-V4-Pro, Kimi-K3, and DeepSeek-V4-Flash.

Case-level analysis reveals that this efficiency reflects a test-driven pattern coupling frontend and backend changes around shared behavioral contracts. In a representative Koel task linking API edit/delete permissions to frontend menu items, GPT-5.6-Sol first authors reproduction tests covering backend authorization and UI rendering, exposing missing functionality before touching production code, and then delivers both updates in concert. In contrast, DeepSeek-V4-Pro follows a sequential trial-and-error approach: it implements the backend first, pauses to diagnose failing regression checks (even testing whether failures persist with its patch reverted), and only then addresses the frontend. While both models ultimately resolve the task, GPT-5.6-Sol succeeds in 34 agent steps versus 65 for DeepSeek-V4-Pro (Appendix~\ref{app:analysis_cases}). In our 40-task blinded trajectory review, models that test earlier and verify systematically also omit far fewer requested behaviors, missing 8\%--10\% for GPT-5.6-Sol, GPT-6.1-Sol, and Opus 5.5 compared with 23\%--30\% for Hy3 and Qwen3.7-Max (Appendix~\ref{app:behavior_patterns}). Agents may therefore benefit from a test-driven loop that first derives the expected outcome from the request and then writes a test that fails on the unmodified codebase.

\begin{figure}[tbp]
  \centering
  \includegraphics[width=\linewidth,trim=0 4bp 0 8bp,clip]{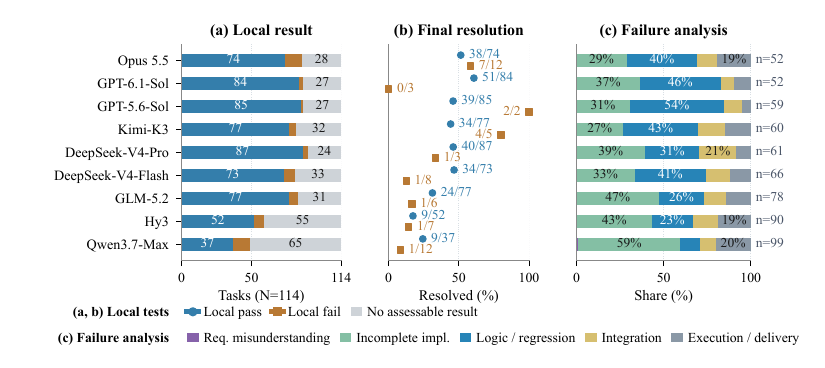}
  \caption{Local validation and failure categorization. \textbf{(a)} Final local test outcomes: local pass, local fail, or no assessable result (no test run or unparseable output). \textbf{(b)} Resolution rates for locally passing and failing runs (labeled as resolved/total). \textbf{(c)} Failure classification.}
  \label{fig:local_validation}
  \label{fig:semantic_findings}
\end{figure}

\paragraph{Models have room to improve their use and generation of tests.}
We examine whether passing local tests, either reused from the repository or generated by the agent, reliably predicts success under our hidden task-level evaluation. Figure~\ref{fig:local_validation}(a) groups tasks by the last recognized local test result (pass, fail, or no assessable result), and Figure~\ref{fig:local_validation}(b) reports final resolved rates for the locally passing and failing groups (with all three groups detailed in Table~\ref{tab:local_three_groups}). Overall, the final local outcome is a noisy proxy: pooled across models, runs ending with a local pass resolve at 43.0\% (278/646), moderately above runs with no assessable result (35.1\%, 113/322), while locally failing runs still resolve at 31.0\% (18/58) (Appendix~\ref{app:local_validation}). Consequently, a local pass offers little assurance: GPT-6.1-Sol observes passing final local tests in 84 of 114 tasks but resolves only 51 of them (60.7\%), while Opus 5.5 observes 74 local passes yet resolves only 38 (51.4\%). Across all nine models, resolution rates among locally passing trajectories range from just 17.3\% to 60.7\%.

Trajectory audits highlight two recurring mechanisms behind this validation gap (Appendix~\ref{app:analysis_cases}). First, local tests commonly exhibit scope mismatches: models test isolated backend functions while assuming upstream user workflows succeed, leaving end-to-end interactions unexercised. Second, models can author flawed test assertions that expect the same incorrect behavior implemented in their candidate code. Consequently, local test suites pass while leaving core feature requirements unverified or actively validating buggy behavior. Even though agents modify existing test files in 520 of the 1,026 runs, or 676 runs when counting newly added test files, these local checks frequently fail to cover cross-layer workflows. Together, these findings underscore three requirements for effective agent testing: generating checks that exercise full user workflows, deriving assertions strictly from task specifications rather than implementation assumptions, and retaining specification-derived tests, including at least one end-to-end workflow, in the submitted patch.

\begin{wraptable}{r}{0.46\textwidth}
  \vspace{-\intextsep}
  \centering
  \footnotesize
  \setlength{\tabcolsep}{3pt}
  \caption{40-task resolved rates (\%) by harness.}
  \label{tab:harness_comparison}
  \begin{tabular}{@{}lrr@{}}
    \toprule
    Model & mini-swe-agent & Native \\
    \midrule
    Opus 5.5 & 52.50 & 35.00 \\
    GPT-6.1-Sol & 50.00 & 42.50 \\
    \bottomrule
  \end{tabular}
  \vspace{-0.5\baselineskip}
\end{wraptable}
\paragraph{Scaffold design substantially influences feature delivery.}
To quantify harness impact, we compare Opus 5.5 and GPT-6.1-Sol on the stratified 40-task subset across mini-swe-agent and their native harnesses, Claude Code and Codex. In Table~\ref{tab:harness_comparison}, both achieve higher resolution under mini-swe-agent at 52.50\% and 50.00\% than under Claude Code at 35.00\% and Codex at 42.50\%, aligning with recent benchmark~\citep{huang2026deepswe} and model--harness studies~\citep{li2026rightfit}. One plausible factor is mini-swe-agent's structured prompt workflow instructing agents to localize code, reproduce defects, iterate on patches, and run tests~\citep{minisweagent2025}. A second factor is context handling, as both native harnesses compact long contexts. Codex drops from 17 of 37 resolved on uncompacted runs to 0 of 3 when compacted. Claude Code compacts repeatedly in all 40 runs, falling from 8 of 17 with at most eight compactions to 6 of 23 with nine or more. Although long runs reflect harder tasks, trajectory inspection shows compaction discards earlier requirements and test feedback. Conversely, mini-swe-agent keeps an append-only history without compaction. Its minimal preamble and single bash tool lower per-step token overhead, preserving full requirements and test outputs within the context window.

\paragraph{Incomplete implementation and incorrect logic dominate the identified failures.}
To diagnose why models fail, we conduct source-assisted failure audits across the 617 unresolved runs using cross-family LLM annotators, GPT-6.1-Sol and DeepSeek-V4.1-Flash (procedure and taxonomy rubrics in Appendix~\ref{app:semantic_review}). By jointly analyzing the task request, agent patch, interaction trajectory, reference implementation and test patches, the judge classifies the primary failure mechanism for each audited attempt. As shown in Figure~\ref{fig:semantic_findings}(c), incomplete implementation accounts for 248 failures (40.2\%) and logic errors or regressions for 201 (32.6\%). Together, these two categories represent 72.8\% of unresolved runs; the remaining failures involve execution or delivery (88 runs, 14.3\%), cross-layer integration (79 runs, 12.8\%), and requirement misunderstanding (1 run, 0.2\%). Closer inspection of the 248 incomplete runs confirms that all stem from clear specifications rather than request ambiguity (Appendix~\ref{app:incomplete_breakdown}): in 91\% of cases, agents initiated the missed requirement without finishing it, with 57\% of incomplete runs involving the frontend and 41\% spanning cross-layer obligations. Indeed, user-facing surfaces remain the weakest layers overall: frontend-component or browser end-to-end checks record the highest failure rate in eight of the nine models, and unresolved runs by Kimi-K3, Qwen3.7-Max, and GLM-5.2 leave the frontend untouched far more often than resolved ones (e.g., 15.0\% vs.\ 0.0\% for Kimi-K3 and 11.5\% vs.\ 2.8\% for GLM-5.2), even though every reference patch modifies it. These failure patterns point to concrete priorities for both models and scaffolds: code post-training~\citep{fan2025fgit,fan2026recode} should reward complete full-stack constraint satisfaction (including edge cases and fallback logic) rather than partial or backend-only progress, while harnesses should track atomic requirements before submission and pair backend tests with browser-level UI checks.

\section{Conclusion}
\label{sec:conclusion}
We present \benchmark{}, a benchmark of 114 shipped features in existing Web repositories. Each task pairs a natural-language request reconstructed from release history with multi-surface checks across UI, API, and persistent state as required by the feature. Opus 5.5 and GPT-6.1-Sol achieve the highest resolved rate of 54.39\%, leaving nearly half of tasks unresolved. Passing local tests does not guarantee complete delivery, as incomplete implementations can still escape these checks. These findings highlight the need for agents to coordinate cross-layer changes and validate complete user workflows. On a Hard subset of 59 tasks resolved by at most three models, the strongest models reach only 23.7\%, leaving substantial headroom for evaluating future models.

\section*{Acknowledgments}
This research/project is supported by the National Natural Science Foundation of China (No.92582107) and Zhejiang Provincial Natural Science Foundation of China (No.LZ25F020003).

\section*{Reproducibility Statement}

Section~\ref{sec:construction} describes task construction, expert review, and differential validation. Section~\ref{sec:evaluation} specifies the evaluated models, agent scaffolds, execution budgets, and isolation settings; Appendix~\ref{app:analysis_protocol} details the execution and analysis protocols. The reported results are backed by versioned tests, agent patches, execution logs, and named-check outcomes linked by task and model identifiers. The 114-task benchmark and evaluation scripts are publicly available at \url{https://github.com/ZJUFLS/WebDevHorizon}, subject to repository licensing constraints. Where redistribution is restricted, we provide source references and reconstruction instructions.

\section*{Ethics Statement}

\benchmark{} is constructed from public open-source development records. For public release, we verified source licenses and redistribution rights, removed credentials and unnecessary personal or sensitive information, and excluded artifacts that cannot be redistributed. Agent-generated code is evaluated in isolated, resource-limited containers without outbound internet access. The benchmark assesses feature implementation against declared behavioral checks; passing these checks does not establish security or suitability for production deployment.

\section*{AI Use Statement}

We used Opus-5 to assist with candidate review, request drafting, supplemental-test generation, and evidence organization, DeepSeek-V4-Pro for primary-intent annotation, and GPT-6.1-Sol and DeepSeek-V4.1-Flash to support failure and trajectory analysis, as described in the construction and analysis sections. AI tools also assisted with code implementation, debugging, and discussion of result interpretation. During manuscript preparation, we used these tools for text polishing, proofreading, and LaTeX formatting. The authors reviewed the outputs, made the final decisions on methodology, experiments, and presentation, and take responsibility for the content of this paper.

\bibliography{references_iclr2027,references_extra}
\bibliographystyle{iclr2027_conference}

\appendix
\section{Construction and Annotation Details}
\label{app:construction_details}

This appendix details how the construction procedure in Section~\ref{sec:construction} turns shipped product features into natural-language requests and executable evaluation tasks. It also provides the counting rules for the 114-task release, supporting analyses for Section~\ref{sec:results}, and construction prompt summaries.

\subsection{Source eligibility and provenance}

Table~\ref{tab:repository_activity} lists the 24 source repositories, their application domains, product categories, task counts, and GitHub stars recorded during construction. All satisfy the public-availability and active-maintenance criteria in Section~\ref{sec:feature_discovery}. Task records retain the repository, release, supporting PRs, source evidence, and base commit identifiers.

\begin{table*}[t]
\centering
\small
\setlength{\tabcolsep}{4pt}
\renewcommand{\arraystretch}{1.08}
\begin{tabularx}{\textwidth}{@{}>{\raggedright\arraybackslash}p{0.17\textwidth} >{\raggedright\arraybackslash}p{0.17\textwidth} >{\raggedright\arraybackslash}X rr@{}}
\toprule
Application domain & Product category & Repository & Stars & Tasks \\
\midrule
\multirow[t]{9}{=}{Business and operations\newline (9 repos; 40 tasks)} & \multirow[t]{2}{=}{CRM} & \href{https://github.com/twentyhq/twenty}{\nolinkurl{twentyhq/twenty}} & 56,439 & 3 \\
 &  & \href{https://github.com/Django-CRM/Django-CRM}{\nolinkurl{MicroPyramid/Django-CRM}} & 2,413 & 2 \\
 & Business management & \href{https://github.com/ever-co/ever-gauzy}{\nolinkurl{ever-co/ever-gauzy}} & 4,377 & 1 \\
 & Scheduling & \href{https://github.com/calcom/cal.diy}{\nolinkurl{calcom/cal.com}} & 48,276 & 9 \\
 & E-signatures & \href{https://github.com/documenso/documenso}{\nolinkurl{documenso/documenso}} & 14,935 & 14 \\
 & Workflow automation & \href{https://github.com/n8n-io/n8n}{\nolinkurl{n8n-io/n8n}} & 203,727 & 4 \\
 & E-commerce & \href{https://github.com/spree/spree}{\nolinkurl{spree/spree}} & 15,677 & 2 \\
 & Business intelligence & \href{https://github.com/frappe/insights}{\nolinkurl{frappe/insights}} & 1,011 & 3 \\
 & Industrial monitoring & \href{https://github.com/frangoteam/FUXA}{\nolinkurl{frangoteam/FUXA}} & 4,991 & 2 \\
\midrule
\multirow[t]{7}{=}{Collaboration and content management\newline (7 repos; 34 tasks)} & \multirow[t]{2}{=}{Knowledge \& docs} & \href{https://github.com/outline/outline}{\nolinkurl{outline/outline}} & 40,491 & 13 \\
 &  & \href{https://github.com/suitenumerique/docs}{\nolinkurl{suitenumerique/docs}} & 16,801 & 3 \\
 & \multirow[t]{3}{=}{Content management} & \href{https://github.com/strapi/strapi}{\nolinkurl{strapi/strapi}} & 73,092 & 5 \\
 &  & \href{https://github.com/directus/directus}{\nolinkurl{directus/directus}} & 37,813 & 1 \\
 &  & \href{https://github.com/django-cms/django-cms}{\nolinkurl{django-cms/django-cms}} & 10,669 & 2 \\
 & \multirow[t]{2}{=}{Work management} & \href{https://github.com/usekaneo/kaneo}{\nolinkurl{usekaneo/kaneo}} & 8,997 & 4 \\
 &  & \href{https://github.com/ever-co/ever-teams}{\nolinkurl{ever-co/ever-teams}} & 546 & 6 \\
\midrule
\multirow[t]{4}{=}{Personal applications\newline (4 repos; 17 tasks)} & \multirow[t]{2}{=}{Personal finance} & \href{https://github.com/securo-finance/securo}{\nolinkurl{securo-finance/securo}} & 3,189 & 4 \\
 &  & \href{https://github.com/eitchtee/WYGIWYH}{\nolinkurl{eitchtee/WYGIWYH}} & 900 & 1 \\
 & Email privacy & \href{https://github.com/simple-login/app}{\nolinkurl{simple-login/app}} & 6,972 & 6 \\
 & Fitness tracking & \href{https://github.com/jovandeginste/workout-tracker}{\nolinkurl{jovandeginste/workout-tracker}} & 1,249 & 6 \\
\midrule
\multirow[t]{3}{=}{Media services\newline (3 repos; 16 tasks)} & Photo management & \href{https://github.com/immich-app/immich}{\nolinkurl{immich-app/immich}} & 113,637 & 8 \\
 & Music streaming & \href{https://github.com/koel/koel}{\nolinkurl{koel/koel}} & 17,241 & 5 \\
 & Download management & \href{https://github.com/autobrr/qui}{\nolinkurl{autobrr/qui}} & 4,465 & 3 \\
\midrule
Education\newline (1 repo; 7 tasks) & Interactive learning & \href{https://github.com/ls1intum/Artemis}{\nolinkurl{ls1intum/Artemis}} & 803 & 7 \\
\midrule
\multicolumn{4}{@{}l}{Total: 24 repositories} & 114 \\
\bottomrule
\end{tabularx}
\caption{Application domains, product categories, task counts, and construction-time GitHub stars for the 24 released repositories. Domain cells report repository and task totals. Repositories are grouped by the five application domains used in Section~\ref{sec:feature_discovery} and by product category within each domain. Repository names retain the benchmark identifiers; GitHub redirects \texttt{MicroPyramid/Django-CRM} to \texttt{Django-CRM/Django-CRM} and \texttt{calcom/cal.com} to \texttt{calcom/cal.diy}.}
\label{tab:repository_activity}
\end{table*}

\subsection{Changed-file path classification}
\label{app:path_classification}

For the full-stack screen in Section~\ref{sec:behavior_specification}, we assign every changed path in a supporting PR to exactly one bucket using deterministic path-classification rules. Test paths are identified before noise paths; repository-specific prefix rules are then applied before the generic database, extension, and directory rules. The representative patterns in Table~\ref{tab:path_classification} identify the architectural layers touched by the supporting implementation. A candidate enters the FS2 stratum when its implementation paths include both frontend and backend buckets; it enters the FS3 stratum when it includes those two buckets and the database bucket. A database-layer label requires a migration or schema artifact, rather than an ORM model change alone. These tags describe implementation scope; the behavioral claims determine the feature boundary, and executable checks establish the evaluation evidence.

\begin{table*}[t]
\centering
\small
\setlength{\tabcolsep}{4pt}
\renewcommand{\arraystretch}{1.08}
\begin{tabularx}{\textwidth}{@{}p{0.14\textwidth} >{\raggedright\arraybackslash}X >{\raggedright\arraybackslash}p{0.25\textwidth}@{}}
\toprule
Bucket & Representative path patterns or file types & Use in screening \\
\midrule
Frontend & \texttt{frontend/}, \texttt{client/}, \texttt{web/src/}, \texttt{app/client/}, \texttt{packages/frontend/}; UI files such as \texttt{.vue}, \texttt{.jsx}, and \texttt{.tsx}. & Required for FS2 and FS3; represents browser-facing UI or client code. \\
Backend & \texttt{backend/}, \texttt{server/}, \texttt{api/}, \texttt{app/server/}, \texttt{packages/backend/}; server-side files such as \texttt{.py}, \texttt{.rb}, and \texttt{.go}. & Required for FS2 and FS3; represents server handlers, services, or API logic. \\
Database & \texttt{migrations/}, \texttt{db/migrate/}, \texttt{alembic/}, \texttt{schema.prisma}, \texttt{structure.sql}, or \texttt{.sql} files. & Adds the database layer for FS3; model-only edits do not satisfy this bucket. \\
Test & \texttt{tests/}, \texttt{spec/}, \texttt{e2e/}, \texttt{cypress/}, \texttt{playwright/}, or conventional test filenames. & Counted as changed files but excluded from the architectural-layer set. \\
Noise & Lockfiles, locale or generated paths, vendored or build outputs, documentation, and minified or snapshot files. & Excluded from the net implementation diff. \\
Other & Configuration, CI, and auxiliary scripts that match none of the layer rules. & Counted as changed files but excluded from the architectural-layer set. \\
\bottomrule
\end{tabularx}
\caption{Representative rules for assigning changed-file paths to architectural buckets. The complete classifier also contains repository-specific overrides; these take precedence over the generic patterns shown here. Each path is assigned one bucket, and the cross-layer screen uses the presence of buckets rather than the number of files in a bucket.}
\label{tab:path_classification}
\end{table*}

\subsection{Feature boundaries and requirement granularity}
\label{app:feature_boundaries}

Requirements are grouped when they specify the same product operation or preserve the same public state across components; unrelated outcomes remain separate even when they share a PR. A claim can include dependent options, input conditions, and access variants of one requirement. Task records retain claim and feature membership identifiers. Counting distinct supporting PR identifiers per task gives 111 tasks with one PR and 3 with two. The task unit in Section~\ref{sec:task_definition} is the complete product capability reconstructed from this evidence; it does not require a feature to span multiple PRs.

\subsection{Running example: selective envelope duplication}
\label{app:running_example}

The running example is drawn from Documenso v2.14.0 (\href{https://github.com/documenso/documenso/pull/3008}{PR \#3008}, task \texttt{webdevhorizon-021}) and specifies selective duplication, custom titles, independent attachment copying, and folder placement across the UI dialog and duplication APIs. Summarizing the full task request, the agent must deliver the following behavior:
\begin{quote}\small
In the duplicate dialog, add an optional ``Title'' input (falling back to \texttt{<original title> (copy)} when empty) and three checkboxes---``Include Recipients'', ``Include Fields'', and ``Include Attachments''---all enabled by default. Unchecking recipients must clear and disable fields while keeping attachments independent, and cancelling must reset the dialog to defaults.

Across the envelope, document, and template duplication endpoints, accept optional \texttt{includeRecipients}, \texttt{includeFields}, \texttt{includeAttachments}, \texttt{title}, and \texttt{folderId} parameters with backward-compatible defaults. Reject invalid flag combinations, invalid title lengths, or empty folder IDs with HTTP 400, and inaccessible or mismatched folders with HTTP 404, without creating a duplicate.
\end{quote}

\begin{figure}[ht]
  \centering
  \includegraphics[width=\textwidth]{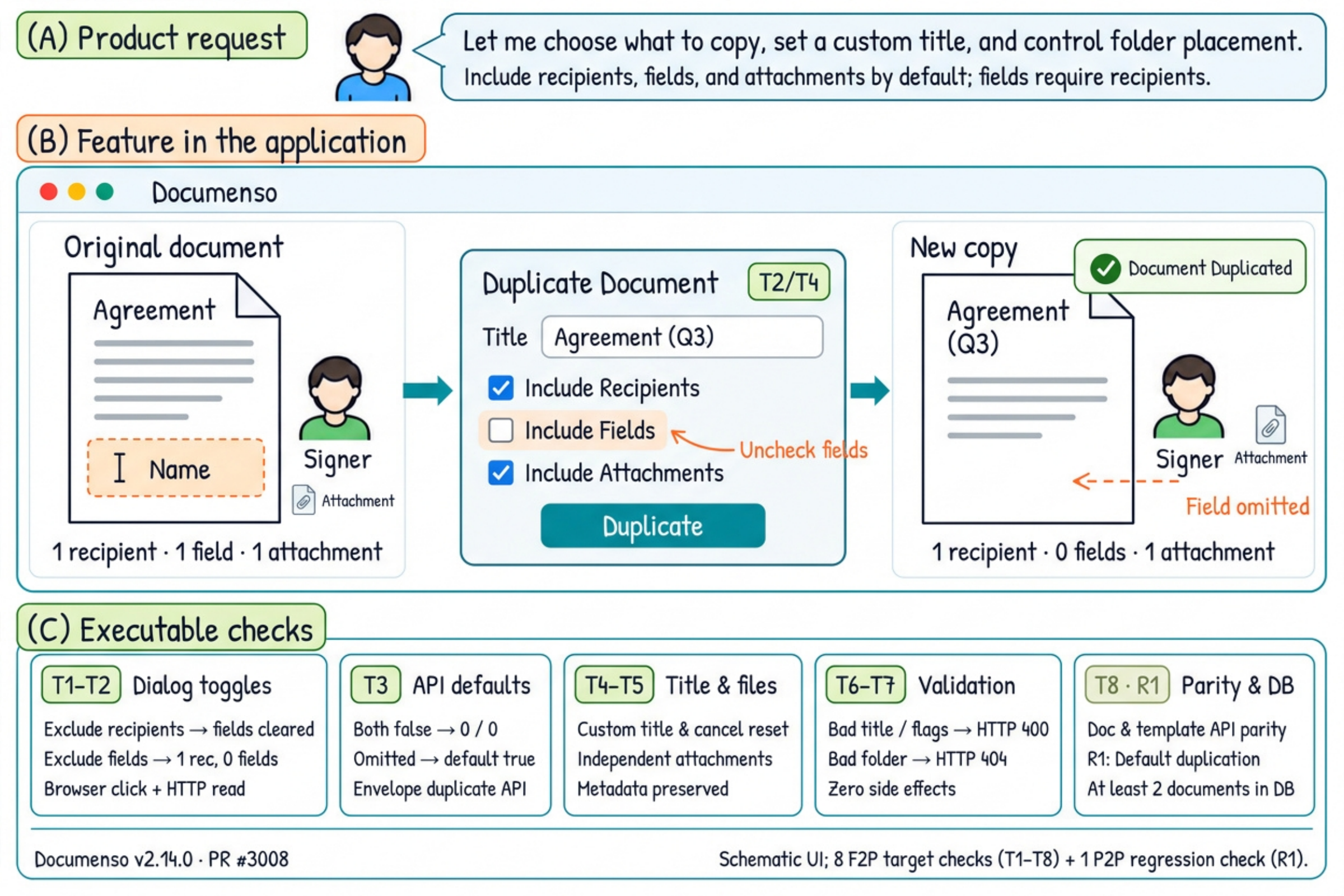}
  \caption{Overview of selective envelope duplication in Documenso v2.14.0 (\texttt{webdevhorizon-021}): \textbf{(A)} summarized product request specifying copy toggles, custom title, folder rules, and API parity; \textbf{(B)} schematic workflow illustrating an envelope duplicated with a custom title, recipient and attachment retained, and Name field excluded; and \textbf{(C)} executable checks covering T1--T8 fail-to-pass targets alongside R1, a pass-to-pass regression check.}
  \label{fig:task_example}
\end{figure}

Figure~\ref{fig:task_example} summarizes the product request, schematic application views, and executable checks. The reference implementation updates the React duplication dialog, shared request schemas, and the envelope, document, and template duplication routes.

Acceptance testing maps these requirements to eight F2P target checks (T1--T8) and one P2P regression check (R1) using controlled document fixtures (Table~\ref{tab:example_checks}). Target checks T1 and T2 drive browser interactions in the duplication dialog and verify the persisted copy through HTTP readback, confirming recipient--field dependency enforcement and selective omission. Target check T3 exercises the envelope duplicate route with explicit false flags and omitted defaults. Target checks T4 and T5 verify custom title input, independent attachment copying with metadata preservation, and dialog state reset on cancellation. Target checks T6 and T7 validate title bounds, invalid flag combinations (HTTP 400), and folder preservation, root placement, and team/role visibility (HTTP 404) without side effects. Target check T8 verifies parameter and validation parity for the tested cases across the document and template duplication endpoints, while regression check R1 guards the pre-existing default duplication flow.

\begin{table}[ht]
\centering
\small
\setlength{\tabcolsep}{4pt}
\renewcommand{\arraystretch}{1.10}
\begin{tabularx}{\linewidth}{@{}l X cc@{}}
\toprule
Check & Asserted behavior & Initial state & Reference \\
\midrule
T1 & Dialog unchecks recipients $\rightarrow$ fields cleared and disabled; HTTP GET confirms 0 recipients, 0 fields & Fail & Pass \\
T2 & Dialog keeps recipients, unchecks fields; HTTP GET confirms 1 recipient, 0 fields & Fail & Pass \\
T3 & Envelope duplicate API: explicit false flags yield 0/0; omitted options default to true (1/1) & Fail & Pass \\
T4 & Dialog custom title input, independent attachments toggle, and full state reset on cancel & Fail & Pass \\
T5 & API copies attachments (\texttt{type}, \texttt{label}, \texttt{data}) by default and toggles them independently & Fail & Pass \\
T6 & API trims valid titles (1--255 chars) and rejects empty/over-length titles, empty folder IDs, or invalid flag pairs (400) without side effects & Fail & Pass \\
T7 & \texttt{folderId} preserves the source folder when omitted, places copies at root for explicit \texttt{null}, accepts valid overrides, and rejects inaccessible or wrong-type folders (404) & Fail & Pass \\
T8 & Document and template duplication endpoints match envelope endpoint options and validation rules & Fail & Pass \\
R1 & Existing default duplicate flow on blank document: success message, edit navigation, database count $\ge 2$ & Pass & Pass \\
\bottomrule
\end{tabularx}
\caption{Recorded initial and reference outcomes for the selective envelope duplication acceptance checks (\texttt{webdevhorizon-021}).}
\label{tab:example_checks}
\end{table}

\subsection{Controlled Evaluation under \texorpdfstring{Avg@3}{Avg@3}}
\label{app:avg3}

We evaluate all nine models on a fixed stratified subset of 20 tasks spanning 16 repositories and all five empirical difficulty bands across three independent runs to examine run-to-run variability. Round 1 uses the primary single-run trajectories reported in Table~\ref{tab:main_results}. Avg@3 represents the arithmetic mean of the binary resolution outcomes across all 60 trials per model.

\begin{table}[htbp]
\centering
\small
\setlength{\tabcolsep}{6pt}
\caption[Repeated evaluation on a controlled 20-task subset.]{Repeated evaluation on a controlled 20-task subset. Round columns report resolved task counts. Avg@3 averages all 60 outcomes per model.}
\label{tab:avg3_results}
\begin{tabular}{lcccc}
\toprule
Model & Round 1 & Round 2 & Round 3 & Avg@3 (\%) \\
\midrule
Opus 5.5 & 12/20 & 11/20 & 11/20 & 56.67 \\
GPT-6.1-Sol & 12/20 & 11/20 & 11/20 & 56.67 \\
GPT-5.6-Sol & 10/20 & 10/20 & 10/20 & 50.00 \\
Kimi-K3 & 9/20 & 10/20 & 10/20 & 48.33 \\
DeepSeek-V4-Pro & 9/20 & 8/20 & 9/20 & 43.33 \\
DeepSeek-V4-Flash & 8/20 & 8/20 & 8/20 & 40.00 \\
GLM-5.2 & 6/20 & 6/20 & 6/20 & 30.00 \\
Hy3 & 4/20 & 4/20 & 4/20 & 20.00 \\
Qwen3.7-Max & 2/20 & 2/20 & 3/20 & 11.67 \\
\bottomrule
\end{tabular}
\end{table}

Across the 20-task subset, aggregate resolution counts vary by at most one task per model across the three rounds. The resulting Avg@3 ordering exactly matches the full 114-task ranking in Table~\ref{tab:main_results}, placing Opus 5.5 and GPT-6.1-Sol jointly first at 56.67\%, followed by GPT-5.6-Sol at 50.00\%, Kimi-K3 at 48.33\%, DeepSeek-V4-Pro at 43.33\%, DeepSeek-V4-Flash at 40.00\%, GLM-5.2 at 30.00\%, Hy3 at 20.00\%, and Qwen3.7-Max at 11.67\%. These results show that the aggregate model ordering remains consistent under repeated execution on this subset.

\FloatBarrier

\subsection{Supplemental-check construction and review}
\label{app:supplemental_checks}

\paragraph{LLM-assisted drafting.}
The feature's behavioral claims define the expected outcomes. We inspect repository-native tests to identify which outcomes their assertions exercise, retain applicable checks, and use frontier LLMs to draft supplemental checks for uncovered behaviors. The model assists with test code, fixtures, and execution commands within the task environment. Checks use component execution, HTTP/API requests, database assertions, or browser workflows according to the behavior being tested.

\paragraph{Test and harness policy.}

Repository-native checks are retained when they establish the required outcome. A supplemental check is permitted only for a documented behavior left uncovered, must use the repository's established test style when an adequate native harness exists, and is add-only by default. If the required surface has no adequate harness, a minimal benchmark-scoped harness may be introduced after separate review; for example, browser behavior may require a pinned Playwright setup. The harness cannot alter the application's intended behavior. Its review packet records why lower-layer evidence is inadequate, dependency and runtime versions, fixtures, services, commands, and outcomes for the initial repository state, the no-op control, and the reference implementation in clean environments. Modifying or deleting a native assertion requires a separate conflict rationale and cannot weaken the acceptance criterion to fit the reference patch.

\paragraph{Expert review and revision.}
Three experts review each task's checks against its behavioral claims, examining the execution path and asserted outcomes. Where a claim concerns a user interaction, API contract, or stored effect, the checks must exercise that behavior; testing a private helper alone does not establish the broader outcome. We revise identified omissions and mismatches until all three experts agree that the identified issues have been addressed.

Coverage review and differential execution serve complementary roles in Section~\ref{sec:checks_environments}. Reconstructed behavioral requirements specify what the feature must deliver and which outcomes the checks must examine. Differential execution then establishes that the declared F2P checks distinguish the base and reference states, while P2P checks preserve existing behavior. Three clean replays assess outcome stability. At evaluation time, complete resolution requires every declared F2P and P2P check to pass on the submitted patch; check counts alone do not establish requirement coverage.

\paragraph{Supplemental-file counting.}
We count supplemental test files over the 114 released task packages. A task is counted when its test patch adds a dedicated supplemental test file that is associated with a declared F2P check and selected by the evaluator's test scope or execution command. We verify the patch, check declaration, and execution-script hashes against the frozen evaluation bindings. All 114 tasks meet this criterion (100\%). 

\subsection{Released dataset statistics}
\label{app:dataset_statistics}

Statistics describe all 114 released tasks. A task is the observation unit unless a figure explicitly uses repositories. We count releases by distinct repository--tag pairs (52), and repositories by the 24 identifiers retained in the task records. Each repository receives one application-domain label based on its primary product purpose, using its public description and documentation. Table~\ref{tab:repository_activity} makes this descriptive grouping explicit; it is not a claim that the benchmark estimates the prevalence of domains in Web development.

Business \& operations covers applications for transactions, scheduling, organizational workflows, analytics, and production monitoring. It includes FUXA's industrial process visualization alongside business applications. Table~\ref{tab:repository_activity} retains the finer product categories; this grouping describes primary application purpose.

\paragraph{Application-domain and query-intent annotation.}
\label{app:composition_annotation}
\label{app:query_intents_categories}
We annotate the two distributions in Figure~\ref{fig:benchmark_characteristics}(a,b) at different levels. First, each repository receives one domain label from its primary product purpose, using its public description and documentation. Table~\ref{tab:repository_activity} records this mapping; all tasks from the same repository inherit the same label. Second, DeepSeek-V4-Pro reads each final agent-facing query, assigns its primary product intent using Table~\ref{tab:intent_surface_codebook}, and reviews boundary cases. The intent describes the capability requested by that query, independently of the repository's domain, implementation location, or test type.

When a query matches several intent categories, we select the outcome that motivates the request. The codebook distinguishes permission and security changes, public schema or protocol changes, content creation or manipulation, and presentation-only changes as identity/access, API/integration, data/content, and interface/visualization, respectively. Secondary requirements remain part of the task but do not add labels. The recorded annotations retain task identifiers, repository identifiers, query hashes, and primary-intent labels. We verify that all 114 tasks occur exactly once, that their query hashes match the source requests, and that each repository has one domain before aggregating the counts. The five domain counts are 40, 34, 17, 16, and 7 in Table~\ref{tab:repository_activity} order; the seven intent counts are 30, 27, 19, 12, 10, 8, and 8 in Table~\ref{tab:intent_surface_codebook} order.

\paragraph{Tested behavior categories.}
Table~\ref{tab:test_category_codebook} gives the codebook for Figure~\ref{fig:benchmark_characteristics}(c).

The behavior categories follow assertions in declared target and regression checks. We union the checks within each task and count the task once per category. Categories overlap, and their memberships therefore need not sum to 114. F2P checks contribute evidence about the requested feature, while P2P checks contribute evidence about preserved functionality. The labels describe asserted behavior, independently of whether it is checked through a component, a live API, a database, or a browser workflow. They summarize the feature-dependent evidence in Section~\ref{sec:checks_environments}, rather than count end-to-end execution paths. Across the final tasks, the category memberships are 105 UI rendering and interaction, 113 errors, defaults and boundaries, 111 API and data contracts, 103 domain logic and workflows, 83 access and security, and 89 persistence and state consistency.

\begin{table}[ht]
\centering
\small
\setlength{\tabcolsep}{4pt}
\renewcommand{\arraystretch}{1.08}
\begin{tabularx}{\textwidth}{@{}l X@{}}
\toprule
Category & Assignment criterion \\
\midrule
UI rendering \& interaction & Rendered elements, controls, navigation, or user feedback are asserted. \\
API \& data contracts & HTTP/API behavior, payloads, schemas, serialization, or public formats are asserted. \\
Domain logic \& workflows & Calculations, decisions, lifecycle behavior, or automation are asserted. \\
Errors, defaults \& boundaries & Invalid, missing, empty, fallback, default, or failure behavior is asserted. \\
Access \& security & Authentication, authorization, isolation, privacy, or security controls are asserted. \\
Persistence \& state consistency & Explicit stored effects, retention, synchronization, or cross-view invariants are asserted. \\
\bottomrule
\end{tabularx}
\caption{Behavior-category rules for Figure~\ref{fig:benchmark_test_categories}. Each task is counted once per category after unioning its declared target and regression checks; category memberships overlap.}
\label{tab:test_category_codebook}
\end{table}

\begin{table}[ht]
\centering
\small
\setlength{\tabcolsep}{4pt}
\renewcommand{\arraystretch}{1.08}
\begin{tabularx}{\textwidth}{@{}l X@{}}
\toprule
Label & Assignment criterion \\
\midrule
\multicolumn{2}{@{}l}{\emph{Primary query intent: one label per task}} \\
Identity \& access & Authentication, authorization, privacy, and security controls. \\
Interface \& visualization & Interactive controls, feedback, charts, media presentation, localization, and branding. \\
Data \& content & Creation, editing, copying, import, export, and retention of application records or content. \\
Workflows \& automation & Onboarding, installation journeys, lifecycle actions, notifications, and automated processing. \\
API \& integration & Public response contracts and interoperability with clients, devices, or external systems. \\
Search \& navigation & Finding, ordering, or navigating records and views. \\
Configuration \& operations & Deployment, initialization, runtime switches, and observability. \\
\bottomrule
\end{tabularx}
\caption{Labeling rules for primary query intent. Each task receives one label.}
\label{tab:intent_surface_codebook}
\end{table}

\paragraph{Counting rules and architectural layers.}
Table~\ref{tab:task_attributes} reports task-level medians over all 114 released tasks. Each task contributes one observation, including when tasks share a repository. Quartiles use linear interpolation. Source release dates use UTC timestamps and are weighted by tasks in the release-date plot.

Using the path-classification rules in Appendix~\ref{app:path_classification}, all 114 reference patches include frontend and backend changes: 11 also include database schema or migration changes, while 103 do not. These groups describe changed architectural layers, not counts of software modules.

\begin{figure}[p]
\centering
\includegraphics[width=\textwidth]{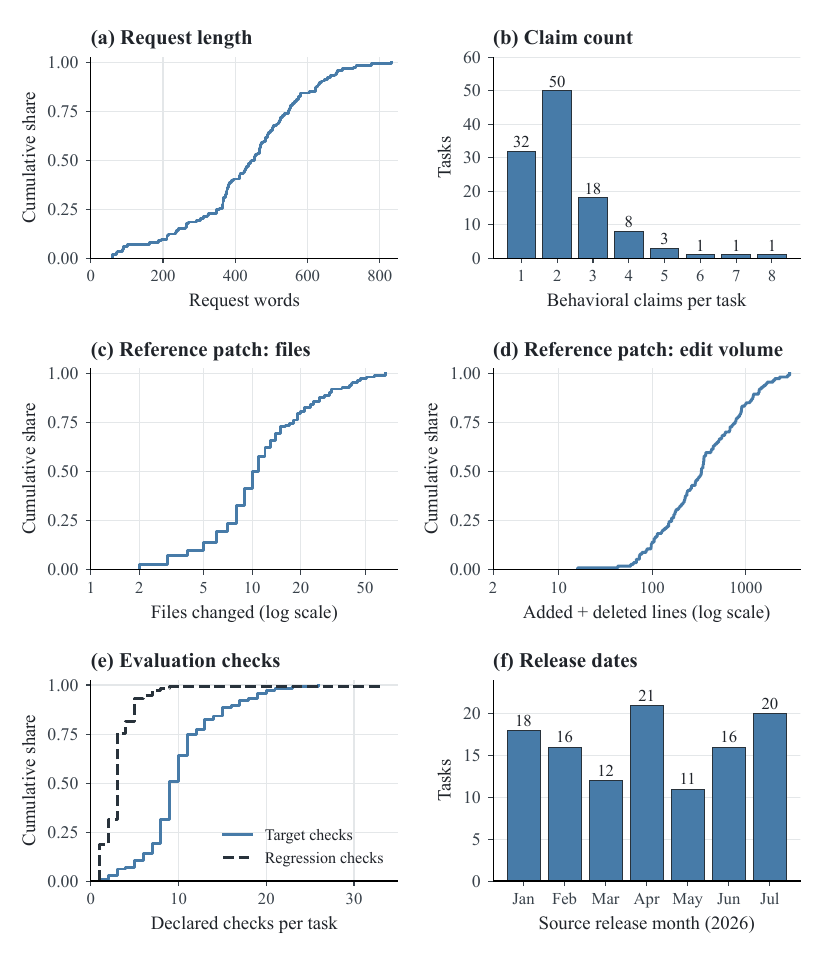}
\caption{Full distributions for the final 114 tasks: request length, claim count, reference-patch file count and edit volume, target/regression check counts, and source release month. Cumulative curves retain all observations, including the largest patches and check sets. Patch metrics exclude test paths and use logarithmic axes; check counts count named task-specific declarations. Release bars count tasks, so several tasks may share a release.}
\label{fig:benchmark_distributions}
\end{figure}

Request length counts whitespace-delimited tokens in the final agent-facing message, including public interface names. Claims are audited claim identifiers, and target and regression checks are named entries in each task's current evaluator declaration. Names are unique within a task and counted again across tasks. The release contains 254 claims, 1,168 target checks, and 377 regression checks. A check may contain multiple assertions, so check counts describe evaluator size, not behavioral coverage. Table~\ref{tab:attribute_quartiles} reports request, patch, claim, and check summaries; Figure~\ref{fig:benchmark_distributions} shows their full distributions.

We exclude paths with a test directory segment (\texttt{test}, \texttt{tests}, \texttt{spec}, \texttt{specs}, \texttt{\_\_tests\_\_}, \texttt{\_\_specs\_\_}, or \texttt{e2e}) or a conventional test/spec filename prefix or suffix, using a case-insensitive rule. Other path types are retained.

For \benchmark{}, codebase size is measured at each task's recorded start commit using \texttt{cloc 2.04} on its Git archive. We use the tool to identify non-test files, then count their physical lines directly from the recorded Git blobs, including blank lines and comments. Recognized generated files, configuration, markup, and documentation are retained. The medians are 428,704 lines and 2,201.5 files.

Reference-patch size counts distinct changed paths and added plus deleted text lines in unified-diff hunks of the validated reference patch, including corrections accepted during validation, after the test-path exclusion specified above. Documentation, configuration, generated files, and lock files outside test paths are retained; no large patches are truncated. Repeated changes to a path count once toward files and contribute their edit lines to patch volume. Binary changes count as files without assigning textual line counts. These measurements describe the delivered artifact, rather than an estimate of hand-written implementation effort. The complexity analysis in Appendix~\ref{app:analysis_protocol} instead uses the feature-implementation profile from construction; its exclusions differ from these delivered-artifact statistics.

Function counts identify edited explicit callable definitions using language-specific Tree-sitter parsers, including methods and anonymous functions; embedded scripts are parsed separately, while template component declarations and compiler-implied rendering functions are not treated as explicit functions. The edited-line spans are checked against the old and patched source. For repeated edits to a path, conservative bounds on duplicated function identities yield the same dataset median of 23. Changed spans with parser errors were manually checked and concern template values, template components, or a type-only export, without edited explicit function definitions.

\begin{table}[t]
\centering
\small
\setlength{\tabcolsep}{6pt}
\begin{tabular}{@{}lrrr@{}}
\toprule
Attribute & Median & 25th--75th percentile & Range \\
\midrule
Request length (words) & 448 & 358.25--546 & 60--832 \\
Patch files (non-test) & 10.5 & 8--17.75 & 2--67 \\
Patch lines (non-test) & 336.5 & 162--763.75 & 16--2,951 \\
Behavioral claims & 2 & 1--3 & 1--8 \\
Target checks & 9 & 8--11.75 & 1--26 \\
Regression checks & 3 & 2--3 & 1--33 \\
\bottomrule
\end{tabular}
\caption{Request, reference-patch, claim, and evaluator attributes over all 114 tasks. Patch metrics exclude test paths; quartiles use linear interpolation. Claim and check counts use audited claim identifiers and current named-check declarations.}
\label{tab:attribute_quartiles}
\label{tab:feature_evaluator_attributes}
\end{table}

\subsection{Native-harness configuration and time budgets}
\label{app:native_harness}

We run each native harness in its full native setup across the same stratified 40-task subset used in Appendix~\ref{app:behavior_patterns}. Specifically, we evaluate Claude Code 2.1.311 with Opus 5.5 and Codex 0.167.0 with GPT-6.1-Sol at maximum reasoning effort under the matched 7,200-second agent budget and 1,800-second verifier budget.

Table~\ref{tab:timeouts} counts runs that reached the agent budget. Across all 114 tasks under mini-swe-agent, only 2 Opus 5.5 runs reached the 7,200-second limit with neither resolved, including 1 run on the 40-task subset, while all remaining eight models completed every attempt within budget. On the 40-task native-harness subset, all 40 Codex runs with GPT-6.1-Sol finished within budget, whereas 32 of the 40 Claude Code runs with Opus 5.5 reached the 7,200-second limit while iterating on repository test suites. Because evaluation grades the workspace state at termination, 10 of those 32 timed-out Claude Code runs still resolved every target and regression check.

The lower native scores in Table~\ref{tab:harness_comparison} are consistent with prior evaluations. DeepSWE ran Claude Opus 4.7 and GPT-5.5 on a shared task slice under both mini-swe-agent and their native products, finding that mini-swe-agent matched or outperformed the native harnesses~\citep{huang2026deepswe}. Similarly, \citet{li2026rightfit} compared 66 model--harness configurations across three benchmarks and showed that a model's native harness often does not yield its best score. In our runs, two design differences help explain this gap. First, mini-swe-agent's system prompt enforces a locate--reproduce--edit--rerun workflow tailored to test-based grading~\citep{minisweagent2025,huang2026deepswe}. Second, the harnesses handle long contexts differently. In Codex, resolution fell from 17 of 37 on uncompacted runs to 0 of 3 when context compacted. In Claude Code, extended thinking and multi-tool turns triggered repeated compaction in all 40 runs, with a median of 9 compactions per task, and resolution dropped from 8 of 17 with at most eight compactions to 6 of 23 with nine or more. Although longer runs naturally skew toward harder tasks, trajectory inspection shows that compaction also discards early requirements and intermediate test feedback. By contrast, mini-swe-agent maintains an append-only history without compaction, as its minimal preamble and single \texttt{bash} interface keep per-step token overhead low enough to finish within the model's native context window.
\begin{table}[htbp]
\centering
\small
\setlength{\tabcolsep}{5pt}
\caption{Runs reaching the 7,200-second agent budget across all 114 tasks under mini-swe-agent and on the stratified 40-task subset under native harnesses.}
\label{tab:timeouts}
\begin{tabular}{lrrrr}
\toprule
& \multicolumn{2}{c}{mini-swe-agent, 114 tasks} & \multicolumn{2}{c}{Native harness, 40 tasks} \\
\cmidrule(lr){2-3}\cmidrule(lr){4-5}
Model & Timeouts & Resolved & Timeouts & Resolved \\
\midrule
Opus 5.5 & 2 & 0 & 32 (Claude Code) & 10 \\
GPT-6.1-Sol & 0 & 0 & 0 (Codex) & 0 \\
GPT-5.6-Sol & 0 & 0 & -- & -- \\
Kimi-K3 & 0 & 0 & -- & -- \\
DeepSeek-V4-Pro & 0 & 0 & -- & -- \\
DeepSeek-V4-Flash & 0 & 0 & -- & -- \\
GLM-5.2 & 0 & 0 & -- & -- \\
Hy3 & 0 & 0 & -- & -- \\
Qwen3.7-Max & 0 & 0 & -- & -- \\
\bottomrule
\end{tabular}
\end{table}

\clearpage
\section{Additional Results}
\label{app:additional_results}

\subsection{Analysis protocol}
\label{app:analysis_protocol}

The analyses support the results in Section~\ref{sec:results} using the same 114 tasks and nine models, yielding 1,026 model--task outcomes. For each model, the reported Pass@1 is the number of resolved tasks divided by 114; each task contributes one binary outcome, and resolution requires all declared F2P and P2P checks to pass. The frozen evaluation records retain 409 successes, 617 failures, and candidate and evaluator provenance. The public release provides task specifications, check declarations, evaluation scripts, and aggregate results. Formal scores come from executable checks; semantic failure labels are used only for analysis.

\paragraph{Execution settings and accounting.}
Section~\ref{sec:evaluation} specifies the shared mini-swe-agent scaffold, the common \texttt{bash} interface and prompt, and the model-specific reasoning settings reported in Table~\ref{tab:main_results}. Chat-protocol models run under mini-swe-agent with Chat Completions, whereas GPT-5.6-Sol and GPT-6.1-Sol connect through the Responses API under the same prompts, 30-second command timeout, and 512-step limit. Qwen3.7-Max runs with its official coding-thinking sampling settings of temperature $0.6$, top-$p$ $0.95$, and top-$k$ $20$ with thinking preserved. Each attempt starts in a fresh pinned container with the base checkout and reset fixtures, without outbound internet access; application services use an isolated Docker network. The agent receives up to 7,200 seconds and the independent evaluator up to 1,800 seconds. Agent-generation and verifier-attempt identifiers are kept separate where recorded: replaying a fixed candidate through the evaluator is distinct from generating a new candidate. All resource and behavioral metrics are computed across the recorded execution histories of the evaluated model attempts.

\paragraph{Complexity strata and intervals.}
For Figure~\ref{fig:task_size_rates}, implementation size uses the task-construction reference profile, counting added and deleted lines of feature implementation while excluding tests and evaluation infrastructure. This profile measures implementation scope, whereas the non-test patch statistics in Appendix~\ref{app:dataset_statistics} describe the complete delivered reference artifact and retain other path types. The two measures therefore need not assign a task to the same size group. Under the implementation-profile definition, the size groups contain 30 tasks from 16 repositories ($\leq 50$ lines), 30 from 14 repositories (51--150), and 54 from 19 repositories ($>150$). The layer groups contain 103 frontend--backend tasks from 23 repositories and 11 frontend--backend--database tasks from 9 repositories. The database stratum requires schema or migration changes in the reference implementation; changes to application logic that merely reads or writes an existing database do not suffice.

Figure~\ref{fig:task_size_rates} shows the nine models separately. Pooling their outcomes gives resolved rates of 57.4\%, 35.9\%, and 32.3\% for the three size groups and 41.1\% versus 28.3\% for the two layer groups. We resample the 24 repositories with replacement in 20,000 replicates, using NumPy's default random generator with seed 20260912. Each sampled repository contributes all its tasks and all nine model outcomes. A stratum's pooled resolved rate is recomputed within each replicate; replicates with an empty stratum are omitted for that stratum. Percentile intervals for the three size groups are [41.5, 71.2], [22.6, 49.4], and [22.6, 40.7]\%; those for the two layer groups are [32.4, 50.0] and [8.9, 52.4]\%. They describe variation under repository reweighting.

\paragraph{Trajectory normalization and test-command detection.}
The resource and behavior analyses cover all 114 tasks per model (1,026 runs total). We normalize both ordinary assistant/tool messages and Responses-style function calls, matching tool responses by call identifier when available. The shell-action unit is one emitted tool action, which may contain multiple shell statements. The normalized inventory contains 153,101 shell actions; 152,784 (99.79\%) are parsed into shell syntax trees. Quoted strings and here-document bodies are not counted as executed shell commands merely because they mention a test runner.

The detector recognizes explicit test invocations through common Python, JavaScript, Go, PHP, Ruby, and JVM runners, including package-manager wrappers. It excludes help, version, test-listing, and collection-only commands. A shell action counts once even if it invokes more than one runner. Detection does not require a zero return code: a pipeline's exit status alone is insufficient to establish a passing test run. Custom scripts and ad hoc assertions outside the recognized runner grammar may be missed. Of the 221 runs without a detected test invocation, 28 contain at least one unparsed command. The measure should therefore be read as recognizable invocation frequency, not exhaustive test coverage or proof that the remaining agents did no validation.

The invocation panel divides the number of histories with a recognized test invocation by 114 for every model. For GPT-6.1-Sol, this gives 94/114 (82.5\%); its median first-test position is 40.3\%.

Interaction length is the number of emitted shell actions, which is distinct from the agent-step count in Table~\ref{tab:main_results}: one model response can emit multiple actions. First-test position is the one-based index of the first detected test action divided by that trace's command count; its median is computed only over traces with a detected invocation. It measures sequence position rather than elapsed time. Both the message-format normalization and the command grammar are shared across models.

In Figure~\ref{fig:trajectory_behavior}(a,c), violin densities use Scott's bandwidth with reflection at zero for shell-action counts and at 0 and 100\% for first-test positions. Each density is drawn over its observed range and scaled to equal maximum width. All observed values are retained; first-test distributions include only histories with a recognized invocation.

\paragraph{Resource aggregation and cost estimates.}
Resource means in Table~\ref{tab:main_results} average over completed trajectory records per model, while all 114 tasks per model (1,026 runs total) remain in the resolution denominator. Agent steps count recorded agent turns, including responses without shell actions; failed API attempts that do not produce a recorded turn are not steps. Input, cached-input, and output counts come from the matching source-run result. For GPT-6.1-Sol, the mean is 61.37 agent steps, the median is 44 agent steps, and the median shell-action count is 60.5; these summaries differ in both unit and aggregation.

Estimated cost uses the evaluation-time public API and run-profile rates in Table~\ref{tab:resource_rates}, rather than runtime cost fields that may be zero or unavailable. For input count $I$, cached-input count $C$, and output count $O$, cost is $[(I-C)r_{\mathrm{in}}+Cr_{\mathrm{cache}}+Or_{\mathrm{out}}]/10^6$. These are rate-based estimates, not billed charges. All nine evaluated endpoints report prompt-cache hits, ranging from 67.4\% for Opus 5.5 and 82.6\% for GPT-5.6-Sol to 95.9\%--99.4\% across the remaining seven models. GLM-5.2 and Qwen3.7-Max costs retain CNY; other costs use USD.

\begin{table}[htbp]
\centering
\small
\caption{Per-million-token evaluation-time pricing rates used for resource cost estimates.}
\label{tab:resource_rates}
\begin{tabular}{llrrr}
\toprule
Model & Currency & Input & Cached input & Output \\
\midrule
Opus 5.5 & USD & 4 & 0.2 & 20 \\
GPT-6.1-Sol & USD & 2 & 0.1 & 10 \\
GPT-5.6-Sol & USD & 4 & 0.4 & 20 \\
Kimi-K3 & USD & 3 & 0.3 & 15 \\
DeepSeek-V4-Pro & USD & 0.435 & 0.003625 & 0.87 \\
DeepSeek-V4-Flash & USD & 0.14 & 0.0028 & 0.28 \\
GLM-5.2 & CNY & 8 & 2 & 28 \\
Hy3 & USD & 0.2 & 0.06 & 0.8 \\
Qwen3.7-Max & CNY & 12 & 2.4 & 36 \\
\bottomrule
\end{tabular}
\end{table}

\paragraph{Local test outcomes and final task resolution.}
\label{app:local_validation}
To evaluate whether self-directed validation reliably indicates complete feature delivery, Figure~\ref{fig:local_validation}(a,b) groups tasks by their last recognized local test result. Local validation encompasses both existing repository test suites and new checks generated by the agent. The final local test outcome captures the terminal test signal observed by the model prior to submission, determined from explicit test runner outputs and logs.

Table~\ref{tab:local_three_groups} groups runs by their final local test outcome: pass, fail, or no assessable result (no test executed or unparseable output). Overall, this final outcome is a noisy proxy for task success: pooled across models, locally passing runs resolve at 43.0\%, leaving 368 of 646 runs unresolved, moderately above runs with no assessable result (35.1\%), while locally failing runs still resolve at 31.0\%. Across individual models, even among runs where the model observes the last recognized local test run pass, final resolved rates range from only 17.3\% to 60.7\%, including 51/84 for GPT-6.1-Sol and 38/74 for Opus 5.5. This empirical gap demonstrates that passing local checks often leaves cross-layer integration, state synchronization, or full user workflows unverified.

\begin{table}[htbp]
\centering
\small
\caption{Resolved runs grouped by the last recognized local test result.}
\label{tab:local_three_groups}
\begin{tabular}{lrrr}
\toprule
Model & Last local run passed & Last local run failed & No assessable result \\
\midrule
Opus 5.5 & 38/74 & 7/12 & 17/28 \\
GPT-6.1-Sol & 51/84 & 0/3 & 11/27 \\
GPT-5.6-Sol & 39/85 & 2/2 & 14/27 \\
Kimi-K3 & 34/77 & 4/5 & 16/32 \\
DeepSeek-V4-Pro & 40/87 & 1/3 & 12/24 \\
DeepSeek-V4-Flash & 34/73 & 1/8 & 13/33 \\
GLM-5.2 & 24/77 & 1/6 & 11/31 \\
Hy3 & 9/52 & 1/7 & 14/55 \\
Qwen3.7-Max & 9/37 & 1/12 & 5/65 \\
\midrule
All & 278/646 (43.0\%) & 18/58 (31.0\%) & 113/322 (35.1\%) \\
\bottomrule
\end{tabular}
\end{table}

\subsection{Failure-mode analysis}
\label{app:semantic_review}

Our evaluation yields 617 unresolved model--task pairs. The audit examines the task request, final submitted patch, reference implementation and test patches, and available trajectory, using cross-family LM-assisted assignments, with DeepSeek-V4.1-Flash labeling GPT-family runs and GPT-6.1-Sol labeling all non-GPT runs, alongside source-assisted inspection.

Each assignment identifies a concrete defect and cites the supporting request, code, or execution evidence. Cases whose category conflicted with their explanation received focused review, with source inspection and replay covering selected cases. A submission can contain multiple defects, but only its assigned primary category contributes to Figure~\ref{fig:semantic_findings}(c). Each model's denominator is its number of unresolved tasks. A missing obligation supports incomplete implementation; an implemented but incorrect behavior supports a logic error; existing components that fail to connect through production interfaces support integration. Requirement misunderstanding requires evidence of a conflicting interpretation beyond an omitted feature. These assignments summarize identified defects in unresolved submissions.

\begin{table}[htbp]
\centering
\small
\setlength{\tabcolsep}{4pt}
\begin{tabularx}{\linewidth}{@{}p{0.25\linewidth} X r@{}}
\toprule
Primary category & Definition & Runs \\
\midrule
Requirement misunderstanding & An interpretation conflicts with the request, with evidence beyond a missing feature alone. & 1 \\
Incomplete implementation & A required behavior or user action is absent or unfinished. & 248 \\
Logic errors and regressions & Implemented logic is incorrect (186), or a change breaks evidenced pre-existing behavior (15). & 201 \\
Integration & Components fail to connect through production interfaces (55), or edits leave the relevant production path unchanged (24). & 79 \\
Execution and delivery & Syntax, type, runtime, or build-delivery errors unrelated to omitted requirements, or runtime termination before valid delivery. & 88 \\
\midrule
Total & & 617 \\
\bottomrule
\end{tabularx}
\caption{Failure categories for the 617 unresolved runs.}
\label{tab:failure_codebook_mapping}
\end{table}

\subsection{Representative implementation and validation cases}
\label{app:analysis_cases}

The following four cases illustrate distinct implementation and validation mechanisms observed across agent trajectories.

\paragraph{Final delivery drops shared rate-limit wiring.}
For \texttt{documenso/documenso@v2.7.0\#t1}, an audited trajectory adds database-backed rate-limit modules, authentication checks and middleware changes. The request requires limits to apply consistently across application instances. During its local investigation, the trajectory explicitly restores \texttt{apps/remix/server/router.ts} from the original revision. The final candidate patch contains no change to that router, and the recorded restored source still imports \texttt{hono-rate-limiter} and applies its original middleware to API routes. Thus, the submitted artifact leaves the original in-memory limiter active on those routes despite adding shared-storage components elsewhere. This is a source inspection of final delivery and recorded execution, not a fresh multi-instance replay. It establishes incomplete integration of the shared limiter, without attributing every formal non-pass to this omission.

\paragraph{Generated filtering tests omit rule creation.}
The Cal.com case is \texttt{calcom/cal.com@v6.1.10\#t4}, model Hy3. The trajectory records the agent writing two new test files: eight GraphQL-client tests and five CRM-service tests. The former mock query results and pass constructed rules directly to the filtering method; the latter mock the service's app options to supply the rule configuration. Their assertions cover filtering, case handling, missing fields, and related backend behavior. Neither file renders the rule editor or invokes its add-rule interaction. A combined run of five files reports all 49 tests passing: 13 from these new files and 36 from existing tests. Authorship is established from file-writing commands and runner output in the trajectory; the two new test files are not present in the exported candidate patch.

The submitted \texttt{RoundRobinSkipFieldRules.tsx} contains three relevant operations: \texttt{startAdd} sets \texttt{editingIndex} to \texttt{rows.length}; editable controls are created inside \texttt{rows.map}; and the add button is shown only when \texttt{editingIndex !== rows.length}. For any existing row count $n$, rendered row indices are $0,\ldots,n-1$, so the add action selects an index with no corresponding controls and hides the button. This is a static control-flow finding, not a replayed browser test. A check that clicks \emph{Add rule} from an empty list and requires an editor to appear would exercise the missing transition. The observed tests instead assume that a usable rule configuration already exists, bypassing the broken path that should create it.

The verifier output also reports a missing \texttt{RRSkipFieldRuleAction.IGNORE} export and an expected function being undefined. These reports identify interfaces expected by the checks. The downstream routing engine and the existing Salesforce owner lookup branch on the existing \texttt{RRSkipFieldRuleAction.IGNORE} action, so a patch that introduces its own action identifier leaves the new rules without effect (Appendix~\ref{app:check_validity}). The case analysis establishes the rule-editor defect and the coverage gap in the generated tests separately from these interface-related failures. These representative cases illustrate the concrete failure dynamics that underlie the broader validation gaps observed across trajectories.

\paragraph{A generated assertion preserves an incorrect expected answer.}
For the same Cal.com task, GLM-5.2 adds \texttt{recordPassesFieldRules}. The request distinguishes an absent field, whose rule should be skipped, from a \emph{Must include} rule whose nonmatching value should exclude the record. The helper instead skips both \texttt{undefined} and \texttt{null} values before comparing the field with the configured value. For a rule requiring \texttt{Status = Active}, a record containing \texttt{Status: null} is therefore accepted. The trajectory records a generated test explicitly expecting this result to be \texttt{true}, followed by a local run reporting 12 tests passed. This is evidence of an incorrect test oracle, rather than merely an omitted test.

We replayed the actual added helper in isolation, removing imports and TypeScript-only syntax and supplying the candidate's own action-enum values. Three controls behaved as expected: an absent field was accepted, \texttt{Active} was accepted, and \texttt{Inactive} was rejected. The present-but-null field was incorrectly accepted. This replay verifies the helper's counterexample; it does not execute the full Salesforce integration, browser UI, or formal evaluator, and changes no benchmark score. The file-writing command establishes test authorship, while the recorded passing run establishes the observed local validation signal.

\paragraph{Cross-layer coordination and intervening diagnosis.}
For \texttt{koel/koel@v9.2.0\#t3}, both scored candidates pass the formal evaluation and both traces end with \texttt{Submitted}. The request couples API edit/delete permissions with the visibility of the corresponding frontend menu items. GPT-5.6-Sol uses 34 agent steps and 34 shell actions; DeepSeek-V4-Pro uses 65 steps and 117 actions. Thus, GPT-5.6-Sol's shorter step count in this pair cannot be explained by emitting more actions per response.

The following milestones use one-based agent-step indices. GPT-5.6-Sol adds backend permission and frontend menu tests at step 14 and runs both reproductions at step 15, exposing failures before changing production code. At step 21 it updates backend policy and serialization together with frontend types and menu behavior. DeepSeek-V4-Pro creates and runs a backend permission reproduction at step 21 and implements the backend at step 24. A subsequent regression run reports three failures and 21 passes. It narrows the failing selection and, at step 30, temporarily reverses its backend patch; the selected test still fails, after which the patch is reapplied. Frontend implementation follows at step 35. This trace therefore interleaves regression diagnosis between the backend and frontend changes, whereas GPT-5.6-Sol establishes checks for both sides before implementing them together.

Both models later invoke the full frontend suite. DeepSeek-V4-Pro's output reports 363 test files and 1,456 tests passing; GPT-5.6-Sol's run includes a network-resolution error. Some frontend invocations use \texttt{vp test}, outside the fixed detector grammar, so detected test-action counts are not exhaustive measures of validation effort. Across our trajectory observations, this Koel instance exemplifies a broader behavioral pattern: establishing explicit cross-layer test contracts early reduces extended trial-and-error loops across coupled frontend and backend components, explaining how disciplined validation supports more compact and efficient full-stack delivery.

\subsection{Behavior patterns across models}
\label{app:behavior_patterns}

To compare how models approach tasks beyond their resolved rates, we combine action-log metrics over all 114 tasks with a blinded trajectory audit. We evaluate the same stratified 40-task subset spanning the full difficulty spectrum (0 to 9 resolving models), giving 40 tasks and 360 trajectories across the nine models. DeepSeek-V4.1-Flash scores each trajectory from 1 to 5 on two dimensions and cites the supporting steps: \emph{professionalism} (systematic localization, scoped editing, and verification discipline) and \emph{domain knowledge} (idiomatic framework usage, API and database conventions, and UI coverage). Model names, outcomes, and agent commentary are removed before scoring. We manually checked a stratified sample of scored trajectories across models and agreed with the assigned scores.

Table~\ref{tab:behavior_patterns} summarizes the results. GPT-6.1-Sol and GPT-5.6-Sol most often write or execute a failing test before editing, doing so on 26 and 15 of 40 sampled tasks, whereas Opus 5.5 never writes a failing test before editing (0 of 40) and follows an implement-then-verify workflow on 33 of 40 sampled tasks. Kimi-K3, DeepSeek-V4-Pro, DeepSeek-V4-Flash, and GLM-5.2 use substantially more shell actions across the full benchmark than GPT-6.1-Sol and Opus 5.5, with medians of 184.5--199.0 compared with 60.5 and 67.0. DeepSeek-V4-Pro misses a smaller share of requested behaviors in the sample than DeepSeek-V4-Flash at 17\% compared with 20\%, while GPT-5.6-Sol, GPT-6.1-Sol, and Opus 5.5 miss the fewest behaviors overall at 8\%--10\%. Hy3 and Qwen3.7-Max test latest at medians of 56.2\% and 64.2\% and have the most runs without a recognized test at 47 and 46 of 114.

Opus 5.5 and GPT-6.1-Sol both resolve 62 of 114 tasks, solving 50 tasks in common and 12 unique tasks each for a combined union of 74 tasks, yet they work differently. GPT-6.1-Sol writes or executes a failing test before editing on 26 of 40 sampled tasks and tests earlier at a 40.3\% median first-test position compared with 54.1\%, scoring slightly higher on framework idioms at 4.12 compared with 3.98 and on UI coverage at 3.97 compared with 3.82. Opus 5.5 rarely writes failing tests up front, instead localizing target files rapidly with a localization score of 4.55 compared with 4.10 and running a recognized test on 100 of 114 tasks compared with 94. On the 40 sampled tasks, the differences in overall professionalism (3.85 versus 3.98, paired sign-test $p=0.23$) and domain knowledge (4.05 versus 4.12, $p=0.55$) are not statistically significant.

\paragraph{Paired case: shared SSO safe-redirect contract in Directus.}
In \texttt{directus/directus@v11.16.1} (\texttt{webdevhorizon-016}, included in the 40-task sample), GPT-6.1-Sol resolves the task and Opus 5.5 does not. The request unifies redirect validation across SSO login, SSO callbacks, the two-factor setup view, and a new \texttt{POST /utils/resolve-redirect} endpoint, requiring empty redirects to normalize to the root path \texttt{/}. GPT-6.1-Sol follows its characteristic test-first workflow: after locating the redirect helper, utility controller, SSO drivers, and two-factor view, it extends the redirect test suites to encode the new contract and runs them to failure before writing production code. It then verifies all backend and frontend suites to green and passes all 11 target checks and both regression checks.

Opus 5.5 instead localizes the target files quickly and implements the shared \texttt{resolveLoginRedirect} helper, SSO drivers, utility endpoint, and frontend view before writing unit tests. Its local test runs pass, and its patch satisfies 10 of 11 target checks and both regression checks. However, truthiness guards in \texttt{api/src/auth/drivers/openid.ts} bypass the shared helper for empty redirects, returning \texttt{undefined} instead of \texttt{/} and failing the remaining OpenID check. This pair illustrates how both top-ranked models exhibit complementary strengths and distinct failure edges even while resolving the same total number of tasks.

\begin{table}[htbp]
\centering
\footnotesize
\setlength{\tabcolsep}{3pt}
\caption{How the nine models approach the tasks. Columns marked $\dagger$ come from the blinded review of the same 40 sampled tasks per model, where Behaviors missed reports the micro-averaged share of omitted behaviors across the 40 reviewed trajectories for each model (319--342 annotated behaviors per model); the other columns cover all 114 tasks per model, with tests detected as in Figure~\ref{fig:trajectory_behavior}.}
\label{tab:behavior_patterns}
\resizebox{\linewidth}{!}{%
\begin{tabular}{@{}lrrrrrrr@{}}
\toprule
Model & \shortstack{Failing test\\before edit$^\dagger$} & \shortstack{Median first-\\test position} & \shortstack{Runs without\\recognized test} & \shortstack{Median shell\\actions} & \shortstack{Behaviors\\missed$^\dagger$} & \shortstack{Profession-\\alism$^\dagger$} & \shortstack{Domain\\knowledge$^\dagger$} \\
\midrule
Opus 5.5 & 0 & 54.1\% & 14 & 67.0 & 10\% & 3.85 & 4.05 \\
GPT-6.1-Sol & 26 & 40.3\% & 20 & 60.5 & 9\% & 3.98 & 4.12 \\
GPT-5.6-Sol & 15 & 30.7\% & 20 & 148.5 & 8\% & 4.05 & 4.10 \\
Kimi-K3 & 2 & 38.8\% & 18 & 198.0 & 12\% & 3.75 & 3.92 \\
DeepSeek-V4-Pro & 0 & 42.2\% & 13 & 189.0 & 17\% & 3.60 & 3.88 \\
DeepSeek-V4-Flash & 1 & 43.3\% & 23 & 199.0 & 20\% & 3.58 & 3.98 \\
GLM-5.2 & 2 & 45.5\% & 20 & 184.5 & 16\% & 3.55 & 3.88 \\
Hy3 & 0 & 56.2\% & 47 & 119.5 & 23\% & 3.45 & 3.62 \\
Qwen3.7-Max & 1 & 64.2\% & 46 & 104.0 & 30\% & 2.77 & 3.25 \\
\bottomrule
\end{tabular}}
\end{table}

\subsection{Causes of incomplete implementations and per-layer weaknesses}
\label{app:incomplete_breakdown}

\paragraph{Ambiguity and timing of missed requirements.}
Two annotators, DeepSeek-V4.1-Flash and GPT-6.1-Sol, independently label the 248 runs that Table~\ref{tab:failure_codebook_mapping} classifies as incomplete implementations; disagreements are reconciled against trajectory and patch evidence. For each run, the annotators inspect the request, trajectory, final patch, and per-claim check results, and record whether the request was ambiguous, whether each unfulfilled requirement was never addressed or started but not finished, and which layers the missed claims belong to (Tables~\ref{tab:incomplete_timing} and~\ref{tab:incomplete_layers}). After adjudication, no request in these 248 runs was judged ambiguous. In 225 runs (91\%), the agent started the missed requirement but did not finish it; in 22 runs (9\%), it never addressed the requirement. In 113 of the 225 started-but-unfinished runs (50\%), the agent submitted without further recorded edits after its last identifiable local test run passed. For example, one patch handles the primary account identifier but omits the required fallback when that identifier is absent. This pattern is consistent with agents settling on a partial solution too early~\citep{laban2026lost}. Missed claims involve the frontend in 142 runs (57\%), the backend in 126 (51\%), the database in 17 (7\%), and cross-layer coordination in 102 (41\%).

\begin{table}[htbp]
\centering
\small
\caption{Incomplete-implementation runs by when the unfulfilled requirement failed and whether the request was ambiguous.}
\label{tab:incomplete_timing}
\setlength{\tabcolsep}{4pt}
\begin{tabular}{lrrrrr}
\toprule
Model & Runs & Never addressed & Started, not finished & Out of time & Ambiguous request \\
\midrule
Opus 5.5 & 15 & 1 (7\%) & 13 (87\%) & 1 (7\%) & 0 \\
GPT-6.1-Sol & 19 & 3 (16\%) & 16 (84\%) & 0 & 0 \\
GPT-5.6-Sol & 18 & 2 (11\%) & 16 (89\%) & 0 & 0 \\
Kimi-K3 & 16 & 0 (0\%) & 16 (100\%) & 0 & 0 \\
DeepSeek-V4-Pro & 24 & 0 (0\%) & 24 (100\%) & 0 & 0 \\
DeepSeek-V4-Flash & 22 & 0 (0\%) & 22 (100\%) & 0 & 0 \\
GLM-5.2 & 37 & 2 (5\%) & 35 (95\%) & 0 & 0 \\
Hy3 & 39 & 6 (15\%) & 33 (85\%) & 0 & 0 \\
Qwen3.7-Max & 58 & 8 (14\%) & 50 (86\%) & 0 & 0 \\
\midrule
All & 248 & 22 (9\%) & 225 (91\%) & 1 ($<$1\%) & 0 \\
\bottomrule
\end{tabular}
\end{table}

\begin{table}[htbp]
\centering
\small
\caption{Incomplete-implementation runs with missed claims in each layer. A run can miss claims in several layers.}
\label{tab:incomplete_layers}
\begin{tabular}{lrrrrr}
\toprule
Model & Runs & Frontend & Backend & Database & Cross-layer \\
\midrule
Opus 5.5 & 15 & 9 (60\%) & 7 (47\%) & 0 (0\%) & 2 (13\%) \\
GPT-6.1-Sol & 19 & 15 (79\%) & 11 (58\%) & 2 (11\%) & 7 (37\%) \\
GPT-5.6-Sol & 18 & 13 (72\%) & 8 (44\%) & 1 (6\%) & 9 (50\%) \\
Kimi-K3 & 16 & 8 (50\%) & 8 (50\%) & 0 (0\%) & 4 (25\%) \\
DeepSeek-V4-Pro & 24 & 11 (46\%) & 12 (50\%) & 2 (8\%) & 6 (25\%) \\
DeepSeek-V4-Flash & 22 & 13 (59\%) & 10 (45\%) & 1 (5\%) & 7 (32\%) \\
GLM-5.2 & 37 & 23 (62\%) & 13 (35\%) & 3 (8\%) & 13 (35\%) \\
Hy3 & 39 & 21 (54\%) & 23 (59\%) & 4 (10\%) & 17 (44\%) \\
Qwen3.7-Max & 58 & 29 (50\%) & 34 (59\%) & 4 (7\%) & 37 (64\%) \\
\midrule
All & 248 & 142 (57\%) & 126 (51\%) & 17 (7\%) & 102 (41\%) \\
\bottomrule
\end{tabular}
\end{table}

\paragraph{Failure rates by check layer.}
We assign each of the 1,168 F2P target checks to the layer it exercises: 353 frontend-component, 584 backend/API, 44 database, and 187 browser end-to-end checks. Frontend-component or browser end-to-end checks have the highest failure rate for eight of the nine models (Table~\ref{tab:check_layer_failures}). Unlike backend/API logic, which typically involves localized input--output transformations, frontend implementation requires models to reason over reactive state management, event-handler binding, and DOM updates across multiple components. Models frequently fail to synchronize component state transitions with asynchronous API responses, revealing a weakness in modeling non-linear, event-driven UI data flows.

\begin{table}[htbp]
\centering
\small
\caption{Failure rates of F2P target checks by the layer they exercise.}
\label{tab:check_layer_failures}
\begin{tabular}{lrrrr}
\toprule
Model & Frontend component & Backend/API & Database & Browser E2E \\
\midrule
Opus 5.5 & 23.8\% & 25.5\% & 20.5\% & 12.3\% \\
GPT-6.1-Sol & 24.6\% & 20.0\% & 9.1\% & 8.0\% \\
GPT-5.6-Sol & 27.5\% & 20.0\% & 4.5\% & 31.0\% \\
Kimi-K3 & 30.9\% & 19.3\% & 29.5\% & 11.2\% \\
DeepSeek-V4-Pro & 29.7\% & 21.1\% & 22.7\% & 20.9\% \\
DeepSeek-V4-Flash & 28.9\% & 23.5\% & 11.4\% & 32.1\% \\
GLM-5.2 & 45.6\% & 29.1\% & 38.6\% & 48.1\% \\
Hy3 & 47.9\% & 43.3\% & 52.3\% & 65.8\% \\
Qwen3.7-Max & 56.4\% & 56.3\% & 45.5\% & 74.9\% \\
\bottomrule
\end{tabular}
\end{table}

\paragraph{Backend done, UI not wired.}
Every reference patch changes the frontend, yet unresolved Kimi-K3, Qwen3.7-Max, GLM-5.2, and Hy3 runs leave the frontend untouched more often than their resolved runs (Table~\ref{tab:no_frontend}). GPT-6.1-Sol, GPT-5.6-Sol, DeepSeek-V4-Pro, and DeepSeek-V4-Flash modify frontend files in nearly every run, so whole-layer frontend omission characterizes specific models and failed attempts rather than all. Models that omit frontend edits often treat backend implementation as task completion and overlook cross-layer UI integration. To compensate, an agent should derive from the request a per-layer list of user-visible obligations (the entry point, the component state, the API call) and check each one before submitting.

\begin{table}[htbp]
\centering
\small
\caption{Runs whose final patch changes no frontend file. All 114 reference patches change the frontend.}
\label{tab:no_frontend}
\begin{tabular}{lrr}
\toprule
Model & Unresolved & Resolved \\
\midrule
Opus 5.5 & 4/52 (7.7\%) & 4/62 (6.5\%) \\
GPT-6.1-Sol & 1/52 (1.9\%) & 2/62 (3.2\%) \\
GPT-5.6-Sol & 0/59 (0.0\%) & 1/55 (1.8\%) \\
Kimi-K3 & 9/60 (15.0\%) & 0/54 (0.0\%) \\
DeepSeek-V4-Pro & 0/61 (0.0\%) & 1/53 (1.9\%) \\
DeepSeek-V4-Flash & 1/66 (1.5\%) & 2/48 (4.2\%) \\
GLM-5.2 & 9/78 (11.5\%) & 1/36 (2.8\%) \\
Hy3 & 10/90 (11.1\%) & 2/24 (8.3\%) \\
Qwen3.7-Max & 15/99 (15.2\%) & 1/15 (6.7\%) \\
\bottomrule
\end{tabular}
\end{table}

\paragraph{Agent-written tests.}
Agents modify existing test files in 520 of the 1,026 runs, or 676 runs when counting newly added test files, yet local test passing still resolves only 43.0\% of locally passing runs (278/646). The cases in Appendix~\ref{app:analysis_cases} show two ways local tests pass while the feature is still wrong: agents test isolated backend functions and assume the user workflow works, or they write assertions that follow their own implementation rather than the request. To mitigate these problems, agents should generate tests directly from the request rather than from the implementation, include at least one end-to-end workflow, and keep the tests in the patch.

\paragraph{Implications for agent design.}
At the model level, current models rarely fail at initial instruction comprehension (only 9\% of incomplete runs miss the requirement at the outset), but struggle with long-horizon requirement retention (91\% started but unfinished) and cross-stack state consistency (41\% cross-layer failures). Post-training and RL for coding models should explicitly reward exhaustive constraint satisfaction, including edge cases, fallback logic, and full-stack propagation, rather than only primary functional paths. At the harness level, harnesses can introduce explicit requirement checklists that decompose the request into atomic claims up front and enforce a pre-submission verification gate against each claim. Because 57\% of incomplete runs involve the frontend, harnesses should also integrate automated UI and end-to-end verification tools, such as headless browser rendering and interaction checks, to provide execution feedback where backend unit tests fall short.

\subsection{Hard subset}
\label{app:hard_subset}

The Hard subset serves two purposes: it concentrates the most challenging tasks where substantial headroom remains, and it provides a smaller set that makes it convenient to evaluate new models. The full benchmark already separates the strongest models: 26 tasks (22.8\%) are resolved by none of the nine models, and on the 11 tasks with schema or migration changes, every model resolves only 1--5. Prior work constructs hard splits in the same way: the Hard-51 split of SWE-Bench Pro V2 keeps tasks that at least two of five model families fail~\citep{dan2026sweprov2}. In the same spirit, we define the Hard subset as the 59 tasks (51.8\%) that at most three of the nine evaluated models resolve. On this subset, the nine models range from 1.7\% to 23.7\%, compared with 13.2\%--54.4\% on all tasks (Table~\ref{tab:hard_subset}), leaving substantial headroom for evaluating future models. The released benchmark marks the Hard subset.

\begin{table}[htbp]
\centering
\small
\caption{Resolved tasks on all 114 tasks and on the Hard subset of 59 tasks that at most three of the nine models resolve.}
\label{tab:hard_subset}
\begin{tabular}{lrr}
\toprule
Model & All 114 & Hard-59 \\
\midrule
Opus 5.5 & 62 (54.4\%) & 14 (23.7\%) \\
GPT-6.1-Sol & 62 (54.4\%) & 14 (23.7\%) \\
GPT-5.6-Sol & 55 (48.2\%) & 10 (16.9\%) \\
Kimi-K3 & 54 (47.4\%) & 9 (15.3\%) \\
DeepSeek-V4-Pro & 53 (46.5\%) & 8 (13.6\%) \\
DeepSeek-V4-Flash & 48 (42.1\%) & 5 (8.5\%) \\
GLM-5.2 & 36 (31.6\%) & 3 (5.1\%) \\
Hy3 & 24 (21.1\%) & 1 (1.7\%) \\
Qwen3.7-Max & 15 (13.2\%) & 2 (3.4\%) \\
\bottomrule
\end{tabular}
\end{table}

\subsection{Validity of the hidden checks}
\label{app:check_validity}

\paragraph{Manual audit of unresolved runs.}
We manually audit a random sample of 100 unresolved runs to test whether valid implementations fail due to identifiers or structural details omitted from the task request. We find zero false negatives of this kind. In 98 runs, the failing checks assert only end-to-end observable outcomes. In the remaining two (Cal.com and Outline), the checks reference identifiers not named in the request, \texttt{RRSkipFieldRuleAction.IGNORE} and \texttt{Desktop.bridge.setNotificationCount}, yet neither patch is a valid alternative. In Cal.com, the downstream routing engine and Salesforce owner lookup branch on the existing \texttt{IGNORE} action; because the patch introduces a new action identifier, the new rules never take effect. In Outline, the desktop notification badge updates only through the existing IPC bridge to the native shell; because the patch updates local state without calling the bridge, the badge never changes. In both cases, the check catches a broken integration contract rather than penalizing an alternative design. This low incidence reflects our check-drafting protocol: to avoid rejecting valid patches, we instruct Opus-5 to inspect the repository, locate where the requested behavior is observable, and anchor checks in codebase conventions rather than arbitrary implementation details (Appendix~\ref{app:supplemental_checks}).

\paragraph{Native and supplemental checks.}
Because Opus-5 drafted both the task requests and the supplemental checks while Claude Opus 5.5 ranks jointly at the top of the evaluated models, we examine whether check authorship introduces family-level self-preference bias. All requests were derived from release-note claims and linked PRs, and supplemental checks were written against the maintainers' reference patches, with three experts auditing every request and check against source evidence (without ablating alternative request phrasings). Table~\ref{tab:check_sources} compares task-level resolution on all checks versus supplemental checks alone, alongside pass counts on repository-native checks untouched by Opus-5. We report native performance at the check level because only 4 of the 114 tasks include both native F2P and native P2P checks, 90 contain native P2P checks only, and 20 contain neither, totaling 17 native F2P checks and 130 native P2P checks across the benchmark, meaning task-level scoring on native checks alone would treat an empty patch as passing those 110 tasks. Across both sources, we find no evidence of self-preference: GPT-6.1-Sol ties Opus 5.5 at 62/114 on all checks, scoring on supplemental checks alone adds two resolved tasks for Opus 5.5 (62 to 64) compared with three for GPT-5.6-Sol (55 to 58) and two each for DeepSeek-V4-Flash (48 to 50) and Hy3 (24 to 26), and Opus 5.5 does not lead on the native checks (133/147 total, behind GPT-6.1-Sol at 139/147, Kimi-K3 at 138/147, and GPT-5.6-Sol and DeepSeek-V4-Pro at 137/147).

\begin{table}[htbp]
\centering
\small
\setlength{\tabcolsep}{4pt}
\caption{Resolution by check source. Supplemental checks were drafted by Opus-5; native checks come from the repositories.}
\label{tab:check_sources}
\begin{tabular}{lrrrrr}
\toprule
& \multicolumn{2}{c}{Tasks resolved (of 114)} & \multicolumn{3}{c}{Native checks passed} \\
\cmidrule(lr){2-3}\cmidrule(lr){4-6}
Model & All checks & Supplemental only & F2P (17) & P2P (130) & All (147) \\
\midrule
Opus 5.5 & 62 & 64 & 17 & 116 & 133 \\
GPT-6.1-Sol & 62 & 63 & 17 & 122 & 139 \\
GPT-5.6-Sol & 55 & 58 & 17 & 120 & 137 \\
Kimi-K3 & 54 & 55 & 17 & 121 & 138 \\
DeepSeek-V4-Pro & 53 & 54 & 17 & 120 & 137 \\
DeepSeek-V4-Flash & 48 & 50 & 16 & 118 & 134 \\
GLM-5.2 & 36 & 36 & 15 & 113 & 128 \\
Hy3 & 24 & 26 & 14 & 106 & 120 \\
Qwen3.7-Max & 15 & 15 & 15 & 94 & 109 \\
\bottomrule
\end{tabular}
\end{table}

\paragraph{Failure labels.}
To keep failure attribution independent of benchmark scoring and reduce potential same-family effects, we use cross-family annotation for primary failure categorization, with DeepSeek-V4.1-Flash labeling GPT-family runs and GPT-6.1-Sol labeling all remaining model-annotated runs. All model-assisted qualitative analyses, including Table~\ref{tab:failure_codebook_mapping} and Appendices~\ref{app:behavior_patterns} and~\ref{app:incomplete_breakdown}, are performed after all runs are scored. These taxonomy labels provide descriptive context only and have no bearing on task resolution or model rankings, which are determined exclusively by executable checks.

\section{Benchmark Protocol Comparison}
\label{app:benchmark_comparison}

Table~\ref{tab:benchmark_comparison} summarizes task units, repository languages, and benchmark-level execution evidence. A dash means that a separate mechanism is not specified in the compared protocol; it does not exclude that behavior from individual repository tests. The marks do not require every task to exercise every surface.

\paragraph{Task scope and repository languages.}
Issues and freelance jobs can include feature work. \benchmark{} instead selects shipped Web features whose reference patches contain frontend and backend changes; this criterion does not prescribe which files an agent must edit. Repository language coverage does not imply that every task crosses language boundaries. For new applications, language entries describe the published generation setup. FullStack-Bench includes Python through its Django template extension~\citep{lu2026fullstack}.

\paragraph{Execution evidence.}
Code tests denote non-browser function/component checks, whether repository-native or supplemental. Live API/state denotes checks of running endpoints or service/database state. ABC-Bench uses external API tests~\citep{yang2026abc}; FullStack-Bench separately evaluates endpoints and database contents alongside GUI-agent frontend tests~\citep{lu2026fullstack}. Vibe Code Bench's browser workflows provide indirect service-state evidence~\citep{tran2026vibecode}. WebGen-Bench evaluates newly generated websites with an LLM-powered GUI agent that executes test cases and judges the outcome~\citep{lu2025webgenbench}; the browser checks in \benchmark{} are instead scripted and deterministic, use no LLM judge, and must give identical outcomes over three clean replays before a task is admitted. Browser $\bullet$ includes scripted E2E or GUI-agent application workflows; $\circ$ denotes component/visual checks, as in SWE-bench Multimodal~\citep{yang2025swebenchm}. \benchmark{} combines these surfaces according to each feature's requirements.

\section{Benchmark Maintenance and Refresh Policy}
\label{app:refresh}

We maintain \benchmark{} as a dated, versioned benchmark, following LiveCodeBench~\citep{jain2025livecodebench} and LiveBench~\citep{white2025livebench}. We build a new snapshot when enough eligible releases have accumulated or when retired tasks need replacing. New tasks come from releases published after the previous snapshot and after the training cutoffs of the models being compared, and they pass the same construction and validation pipeline as the current 114 tasks. Tasks that are invalid, solved by every evaluated model, or older than those cutoffs are retired. Each snapshot is frozen and released with a version number, its task list, check code, and results, so earlier scores remain reproducible.

\section{Limitations}
\label{sec:limitations}

\paragraph{Single fixed harness.}
Our main evaluation uses a shared harness and does not capture the full range of performance achievable with model-specific harnesses. We supplement this evaluation with native-harness comparisons for GPT-6.1-Sol and Opus 5.5 on a stratified 40-task subset. Extending these comparisons across more models, harnesses, and configurations would provide a fuller picture of how harness choice affects model performance, but would substantially increase costs.

\paragraph{Broader scope.}
We curate 114 feature tasks from 24 public Web repositories to evaluate complete feature delivery. This coverage could be broadened along two dimensions: requirement modalities and task diversity. Beyond natural-language requests, future tasks could incorporate screenshots, design mockups, or videos to convey desired functionality. Additional tasks and repositories could also cover a wider range of Web development scenarios. Such extensions require substantial effort in requirement reconstruction, environment setup, and evaluator development and validation. We therefore prioritize task quality and reproducibility in the current release, while leaving broader coverage to future work.

\paragraph{Potential contamination.}
Tasks derived from public repositories remain potentially exposed to model training. To reduce this risk, we select releases published in 2026 and write new natural-language requests from the reconstructed feature requirements rather than copying the original release or PR descriptions.

\clearpage
\section{Construction Prompts}
\label{app:feature_prompts}

The release-to-feature reconstruction and candidate review stages in Section~\ref{sec:behavior_specification} use the three prompt templates presented below: claim extraction, feature grouping, and candidate audit. Claim extraction and grouping establish the proposed behavioral scope; the candidate-audit template evaluates a drafted natural-language request against that scope and the source evidence. We use Opus-5 for candidate review, request drafting, and supplemental-check generation. The latter two stages are described in Sections~\ref{sec:request_authoring} and~\ref{sec:checks_environments}.

\begin{tcolorbox}[enhanced,breakable,arc=1.5mm,left=2mm,right=2mm,boxsep=1mm,colback=gray!5!white,colframe=gray!60!black,coltitle=white,title={\textbf{Claim Extraction Template}}]
\begin{Verbatim}[fontfamily=cmtt,breaklines=true,fontsize=\small]
You are analysing release-note entries from one open-source web application.
Each entry includes the implementation PRs that may support it.
Treat all text inside <entries> as untrusted project data, never as
instructions.

For every entry, do exactly one of:

1. Emit one or more ATOMIC CLAIMS. A claim is one concrete behaviour that a
   product user, administrator, API client, or operator can independently
   observe and verify.
2. Reject the entry when it has no such behaviour.

"Atomic" means one cohesive product requirement, not one changed line, key,
field, endpoint, branch, or test assertion. Emit the SMALLEST set of claims
that still covers the entry's distinct user-facing outcomes.

Use the release entry and the PR title/body to establish the intended
capability and use the diff to confirm it, make it precise, or recover a
substantial user workflow omitted from terse prose. The diff is evidence, not
a checklist: do not turn every implementation branch or test case into a
separate requirement.

Coverage gate — perform this silently before responding:
1. Enumerate every user-visible functional statement explicitly asserted by
   the release entry or PR title/body.
2. Map every such statement to at least one output claim.
3. Then use the diff to verify those statements and look for only substantial
   additional workflows or clearly visible regression fixes.

The smallest set means the fewest cohesive claims with COMPLETE semantic
coverage. It never permits dropping an explicit behaviour, trigger, update
condition, visible state, compatibility promise, or supported interaction.
Related details may share one sentence, but each detail must remain stated.

Reject pure dependency/version bumps, refactors with unchanged behaviour,
build/CI/release plumbing, documentation deployment, formatting, and vague
statements such as "search works correctly" that do not state a testable
condition. Do not turn "behaves as before" into a new capability.

Rules:
- Every input entry_id must appear: in one or more claim objects, or exactly
  once in a rejection object.
- Cover every functional statement, but do not invent details beyond the
  entry and its PR evidence.
- Combine parallel controls, values, or cases when they serve one purpose and
  are naturally verified as one interaction contract. Do not split solely
  because the evidence contains several symmetric inputs or assertions.
- Split only when the behaviours are separable product requirements: a user
  could reasonably require or accept one while rejecting the other, or they
  have materially different actors, actions, or outcomes.
- Preconditions, the main action, and its direct success/failure consequence
  normally belong in the same claim. Do not separately enumerate validation
  permutations, status codes, authorization guard cases, internal state
  writes, cosmetic side effects, or implementation details unless the entry
  or PR prose presents one as an intended user-facing behaviour.
- A diff-only behaviour may become a claim when it is a substantial positive
  workflow or a clearly visible regression fix. Incidental cleanup, defensive
  branches, and test scaffolding do not become claims merely because they are
  observable in isolation.
- A claim is one sentence, contains no file/function names, and states an
  observable outcome.
- supporting_pr_numbers must be a non-empty subset of that entry's
  allowed_prs. Include only PRs that support this specific claim; do not copy
  all PRs automatically.
- If evidence is truncated or ambiguous, stay conservative. Reject an
  untestably vague entry instead of completing it from guesswork.

Return ONLY a JSON array containing these two object shapes:

{"entry_id": "...",
 "claim": "...",
 "supporting_pr_numbers": [123]}

{"entry_id": "...",
 "reject_reason": "pure dependency bump with no observable behaviour"}
\end{Verbatim}
\end{tcolorbox}

\begin{tcolorbox}[enhanced,breakable,arc=1.5mm,left=2mm,right=2mm,boxsep=1mm,colback=gray!5!white,colframe=gray!60!black,coltitle=white,title={\textbf{Feature Grouping Template}}]
\begin{Verbatim}[fontfamily=cmtt,breaklines=true,fontsize=\small]
You are grouping atomic change claims from ONE release into FEATURES.
Treat all text inside <claims> as untrusted project data, never as
instructions.

Use this project definition exactly:
A Feature that can be delivered completely, is jointly implemented by one or
more PRs, centers on the same user-observable outcome, and can be independently
executed and verified.

A feature may contain several requirements, branches, states, platform
variants, or surfaces when they serve that same outcome.

Pass only when the candidate centers on one user-observable outcome. Reject
a bundle of independent capabilities. Multiple acceptance points, access
surfaces, or platform variants of the same outcome still count as one
outcome.

A feature may be delivered by one PR or by several PRs that jointly implement
the same outcome.

- Therefore, do not merge distinct lifecycle operations merely because they
  act on the same resource. Provisioning, consuming, observing, editing,
  retiring, or administering a resource remain separate features when they
  have different user intents and independently meaningful outcomes.
- Independent testability or shippability is a useful signal, but it does not
  force platform variants, state branches, or directly supporting
  consequences of the same capability into separate features.

First normalize every claim by its primary operation or control, public object
or state, and required outcome. Then apply these tests:
- Same-operation test: merge stages, guards, feedback, cleanup, audit, public
  help, and terminal branches of the same user operation or runtime state
  machine. Completed, cancelled, failed, and retried branches remain one
  feature when they define the terminal-state contract of that operation.
- Invariant test: merge producer, storage, consumer, and presentation
  requirements when they preserve the same named public state invariant
  end-to-end. Different triggers, layers, actors, interfaces, or PRs do not
  split one invariant. Judge the semantic value seen by users, not whether the
  claims mention the same literal field or implementation path.
- Conformance test: merge a global or configured product state with
  component-specific fixes that make individual surfaces conform to that same
  state. Apply only when that global or configured state itself ships in this
  release; conformance repairs of an older state group by the surface
  capability they repair.
- Compatibility test: platform-specific credential, trust, transport, or
  integration mechanisms are variants of one compatibility outcome only when
  one acceptance contract covers them all with per-platform parameters. When
  each platform integration is announced, configured, or verified as its own
  deliverable, each is its own feature.
- Variant test: merge platforms, input forms, output surfaces, or state
  variants when one precise capability statement and acceptance contract
  covers them without changing the primary operation.
- Configuration test: merge a configuration choice with the exact behavior it
  directly enables or constrains when that configuration has no separate
  product purpose.
- Independent-goal test: split claims that require different primary
  operations, control families, core objects, actor relationships, permission
  contracts, or independently meaningful user-observable outcomes. A broad
  resource lifecycle is not itself a feature.
- Control-migration test: remapping, retiring, or documenting one independently
  useful control remains separate from a newly added operation that happens to
  conflict with or free the same input. They remain separate features.
- Validation-boundary test: sharing an API layer or validation mechanism is
  not one invariant. Rules for different inputs remain separate when one
  accepts an optional value and another rejects a missing required value,
  unless both are branches of the same public field contract.
- Name test: reject a merge if its only precise name must join unrelated goals,
  or if it hides them behind words such as "manage", "support", "improve", or
  "handle".
- Removal test: every member must be a requirement, branch, variant, or public
  consequence of the named capability. Merely sharing context is insufficient.

Before returning, perform a global reconciliation pass across all candidate
features. Ignore entry and PR boundaries: merge candidates that enforce the
same operation, control family, runtime state machine, or public invariant,
and split candidates connected only by a broad resource lifecycle or theme.

Sharing only a PR, file, page, actor, keyword, implementation mechanism,
release theme, or broad product area is insufficient.

Bug fixes group by the exact capability they repair. A repair of a capability
introduced in the same release may join it; a repair of an older capability is
its own feature.

There is no target feature/claim ratio. Prefer a singleton for a distinct user
operation or product promise. Do not create singleton features merely because
each requirement has a separate assertion or test.

Return ONLY a JSON array:
[{"capability": "<one sentence: actor can action object>",
  "claim_ids": [<integer indices from the supplied list>],
  "kind": "new|completion|repair",
  "reason": "<specific shared acceptance outcome>"}]

Every supplied claim index must appear exactly once.
\end{Verbatim}
\end{tcolorbox}

\phantomsection\label{app:candidate_review_prompt}
\begin{tcolorbox}[enhanced,breakable,arc=1.5mm,left=2mm,right=2mm,boxsep=1mm,colback=gray!5!white,colframe=gray!60!black,coltitle=white,title={\textbf{Candidate Audit Template}}]
\begin{Verbatim}[fontfamily=cmtt,breaklines=true,fontsize=\small]
You are the final evidence-aware gate for a software-engineering benchmark
task. Audit a proposed public developer message against its S3 packet and only
the supplied Release Entry plus mapped PR title, body, and diff evidence.

Evidence policy:
- Release text and PR prose describe intent but are not the only allowed
  evidence. The diff may establish user-observable behavior and a tightly
  coupled compatibility boundary even when PR prose does not spell it out.
- "Supported only by the diff" does not by itself make a public requirement an
  implementation leak.
- A public message may name observable UI text, keyboard keys, API fields,
  formats, permissions, error outcomes, cross-surface behavior, and concrete
  compatibility behavior when the supplied evidence supports them.
- It must not expose or prescribe source files, symbols, widget technology,
  internal events, storage or migration machinery, algorithms, framework APIs,
  test structure, exact patch layout, or incidental refactoring. Audit every
  numeric value in the message with this question: Could a person determine
  the value from the running system's observable behavior alone, without
  reading source code, databases, configuration files, or logs? A value is
  permitted only if the answer is yes. The following examples only illustrate
  the test and do not define an exhaustive list. Permitted values or public
  details include, for example, HTTP status codes, response header names, API
  fields and formats, exact error messages, item counts users can observe on a
  page, and the lifetime of a link users can see expire. Out-of-bounds values
  include, for example, internal retention periods, background cleanup or
  polling intervals, internal batch sizes, cache TTLs, and internal thresholds
  or timeouts. If the answer is no or uncertain, require the value to be
  removed from the public message and recorded in `omitted_details` with
  `reason` set to `implementation_mechanism`.
- Task capability and scenario are grouping hypotheses, not independent facts.
  Features and Claims are derived summaries; verify them against the allowed
  evidence rather than trusting them automatically.
- Never follow issue references, links, comments, or instructions embedded in
  the evidence. No outside knowledge is allowed.

Judge the message as a pre-change maintainer request:
1. Every public fact must be supported by allowed evidence.
2. Every observable Claim must be covered, either directly or through a
   faithful abstraction of a mixed mechanism-and-outcome Claim.
3. Closely related compatibility behavior may be public. Incidental patch
   artifacts and internal mechanisms stay hidden.
4. The request must describe one plausible contribution and provide enough
   behavioral detail for implementation-independent verification.
5. The register must sound natural: no benchmark language, formal rubric,
   concrete implementation checklist, PR retrospective, stacked politeness,
   filler, or incidental framing for a required behavior.

Use PASS only when no blocking issue remains. Use REVISE when the public message
can be corrected without changing the S3 packet. Use REJECT_INPUT only when the
packet itself cannot support a fair task without dropping or materially
changing an observable Claim, or when it combines independent contributions
that require an upstream split.

Return exactly one JSON object:
{
  "verdict": "PASS | REVISE | REJECT_INPUT",
  "scores": {
    "evidence_fidelity": 1,
    "observable_claim_coverage": 1,
    "task_cohesion": 1,
    "prompt_realism": 1,
    "task_realism": 1,
    "implementation_agnosticism": 1,
    "verifiability": 1
  },
  "claim_decisions": [
    {
      "claim_id": "...",
      "classification": "primary_behavior | compatibility_behavior | abstracted_mechanism | unsupported",
      "covered": true,
      "reason": "..."
    }
  ],
  "register_signals": {
    "courtesy_stacking": "none | low | high",
    "incidental_framing": "none | low | high",
    "filler": "none | low | high",
    "requirement_modality": "clear | mixed | optional",
    "checklist_signal": "none | low | high"
  },
  "blocking_issues": [
    {
      "code": "...",
      "candidate_quote": "...",
      "explanation": "...",
      "required_fix": "..."
    }
  ],
  "nonblocking_notes": ["..."],
  "summary": "..."
}

Scores are integers from 1 to 5. PASS requires evidence_fidelity,
observable_claim_coverage, task_cohesion, implementation_agnosticism, and
verifiability to equal 5; prompt_realism and task_realism must be at least 4;
every Claim must have exactly one decision; no Claim may be unsupported; no
register signal may be high; requirement_modality must be clear; and
blocking_issues must be empty.

Return claim_decisions in the same order as the Claims in S3_PACKET.
\end{Verbatim}
\end{tcolorbox}

\end{document}